# The Philosophy of Biolinguistics and the Neo-UnCartesian Linguistic Program

Edward Ruoyang Shi

Affiliations: 1. Center for Mental Health Education, Tianjin University of Finance and Economics Pearl River College

2. Beijing Foreign Studies University

Address: 18 Xiangrui Avenue, Zhouliang Subdistrict, Baodi District, Tianjin, China

Contact: edwardshiruoyangend@gmail.com

## Abstract

This paper proposes the Neo-UnCartesian Linguistic Program (NULP), a neurocognitive account of discourse-level reference. The central empirical claim is that syntactic structure building and referential stabilization are partially dissociable: sentence-level morphosyntax can remain intact while cross-sentential referential tracking degrades under hippocampal damage. To explain this dissociation, NULP advances the Phase Alignment Hypothesis. Referential stabilization occurs when syntactic phase closure is temporally aligned with hippocampal event-model updating under prefrontal control. At phase closure, syntactic structure is reformatted into a relational event representation. Binding is triggered only if relational prediction error exceeds a divergence threshold and hippocampal–prefrontal coherence surpasses a stability threshold, yielding sparse conjunctive indexing. The model generates specific predictions: (i) phase-locked increases in hippocampal–prefrontal theta coherence within ~80–250 ms after phase closure; (ii) nonlinear collapse of reference once indexing load exceeds separation capacity; and (iii) boundary-clustered errors under reduced event-segmentation precision. NULP thus provides a neurally explicit and falsifiable account of how reference can fail despite preserved syntax.

## 1. Introduction

Biolinguistics was originally conceived as the study of the biological foundations of language, emphasizing the genetic and neural endowment that makes linguistic competence possible (Chomsky, 1986; Berwick & Chomsky, 2016). In its classical framing, the “bio” in biolinguistics referred narrowly to the innate properties of the human brain that support grammar, particularly the recursive capacity that underlies the infinite use of finite means. Yet what counts as the “bio” in biolinguistics remains contested, with the term used in different—and sometimes incompatible—ways across the literature (Di Sciullo & Boeckx, 2011; Jenkins, 2000; Martins & Boeckx, 2016). The rise of computational architectures, especially large language models (LLMs), and the broader philosophical vision of “Life 3.0” (Tegmark, 2018) have destabilized this definition. If artificial systems can simulate linguistic behavior with impressive fluency, what remains uniquely biological about human language? This question is no longer peripheral—it lies at the heart of contemporary biolinguistic inquiry.

Classical biolinguistics has been structured around a set of “named problems” that crystallize the field’s core explanatory challenges: Plato’s Problem of how rich linguistic knowledge is acquired from impoverished input, Humboldt’s Problem of unbounded productivity, Descartes’ Problem of creative and context-appropriate language use, and Darwin’s Problem of the evolutionary origins of language (Chomsky, 2005; Fitch, 2017). A closely related challenge—often discussed under what has come to be known as Broca’s Problem—concerns how such abstract grammatical knowledge is implemented and coordinated in real time by neural systems (Poeppel & Embick, 2017). These problems remain foundational, but they cannot be addressed in isolation. As modern interdisciplinary research increasingly emphasizes, evolutionary constraints shape acquisition trajectories (Yang, 2013), productive grammatical knowledge presupposes specific developmental pathways and learning biases (Lidz & Gagliardi, 2015), and creative language use depends not only on formal competence and social-cognitive control (Adger, 2019), but also on the integrity of the neural architectures that support the online integration of structure, memory, and control (Grodzinsky & Santi, 2008).

Moreover, the emergence of artificial intelligence adds a fifth challenge—Turing’s Problem: whether non-biological systems can ever instantiate genuine linguistic meaning (Bender & Koller, 2020; Mahowald et al., 2024; Piantadosi, 2023). This challenge forces biolinguistics to confront a question that cannot be resolved at the level of syntactic form alone: what would count as genuine meaning rather than sophisticated symbol manipulation? Addressing this question requires moving beyond purely abstract accounts toward computationally and neurobiologically grounded explanations of how linguistic representations become anchored in cognitive systems (Poeppel & Embick, 2017). In this expanded problem space, the notion of reference emerges as pivotal. If linguistic meaning is to be more than formal structure, it must involve some mechanism by which structured expressions become stably anchored to entities, events, or mentally represented situations.

Without reference, syntax risks appearing as an empty formalism—a system of uninterpreted symbols in the sense of Chomsky (1995). At the same time, reference cannot be reduced either to syntactic structure alone or to pragmatic inference (Lewis, 1979). Rather, it arises from the coordinated interaction of multiple cognitive systems (Baggio, 2018; Pylkkänen, 2020), most centrally from the interface between syntactic computation and episodic memory, as argued in Shi (2024, 2025). Reference is therefore not a static mapping between words and objects, but a dynamically maintained alignment between linguistic structure and temporally organized event representations, consistent with interactive alignment models of language use (Pickering & Garrod, 2004). It is precisely this dynamic anchoring that distinguishes genuine meaning from mere distributional patterning.

Seen this way, the study of reference also opens a new window on artificial intelligence: under what conditions of interactive alignment and memory integration could machines move beyond symbol manipulation toward genuine referential anchoring? The answer to this question depends crucially on how reference itself is defined and operationalized.

However, “reference” is not a unitary notion, and failing to distinguish its levels risks conceptual confusion. Throughout this paper, the term reference is used in three distinct but related senses. Semantic reference concerns the type-level relation between linguistic expressions and conceptual categories (e.g., dog as a kind), typically modeled within formal semantics. Discourse reference concerns token-level tracking: how a particular entity introduced in discourse is maintained, re-identified, or shifted across sentences. Mental (cognitive) reference concerns the internal representational state that enables a speaker or listener to think about or simulate a specific entity or event. These are distinct explananda. NULP does not claim that they are identical. Rather, it advances a narrower and empirically testable thesis: discourse-level referential stabilization requires a binding operation that integrates syntactic role structure with temporally organized event models. Whether semantic type-level reference is grounded in the same mechanism remains an open empirical question. In what follows, unless explicitly stated otherwise, “reference” refers to discourse-level referential stabilization.

It is within this context that the NULP is introduced, together with its central proposal, the Phase Alignment Hypothesis. NULP argues that linguistic reference does not arise from grammatical structure alone, nor from general cognition in the abstract, but from the coordinated interaction between syntactic computation and episodic memory. In particular, the Phase Alignment Hypothesis holds that reference emerges when structurally defined closure points in syntax — the phases of grammatical derivation — are temporally aligned with event-updating phases in the hippocampal memory system.

Unlike Hinzen and Sheehan’s (2013) Un-Cartesian linguistic program, which locates reference primarily within grammatical structure itself (See also Hinzen, 2014 for related discussion), NULP adopts a cross-modular architecture in which syntax and memory play distinct but complementary roles. The label Neo-UnCartesian is therefore not rhetorical: it marks a substantive shift in how reference, cognition, and grammar are theorized. While both frameworks reject the Cartesian view of language as a code for pre-existing ideas, NULP relocates the locus of reference from grammar alone to the interface between linguistic form and temporally organized experience. On this view, syntax supplies the hierarchical and phase-based scaffolding of linguistic computation, while episodic memory contributes temporally segmented event content. Referential anchoring arises when these two systems are aligned through hippocampal indexing mechanisms (Teyler & Rudy, 2007) coordinated with prefrontal control systems (Fuster, 2015; Badre & Nee, 2018). Reference is thus neither a purely grammatical property nor a pragmatic afterthought, but a biologically grounded process of binding linguistic structure to evolving event models in time.

The purpose of this paper is therefore twofold: first, to develop NULP as a principled philosophical foundation for biolinguistics grounded in cross-modular neurocognitive organization; and second, to show—using the problem of reference as a focal case—how this framework reshapes both classical debates in linguistic theory and contemporary discussions about artificial intelligence.

The paper proceeds in nine sections. Section 2 provides the philosophical reframing,

moving from grammar-centrism to a cross-modular biological architecture and clarifying the limits of strictly grammar-internal accounts of reference. Section 3 develops the mechanistic core of NULP, specifying the Phase Alignment Hypothesis as a threshold-gated state-transition architecture linking syntactic phase closure to hippocampal conjunctive indexing under prediction-error control. Section 4 derives temporally precise and quantitatively discriminable empirical predictions from this architecture, including phase-locked theta-gated binding, nonlinear collapse under index load, and boundary-sensitive referential failure. Section 5 then turns to clinical dissociation evidence, showing how hippocampal amnesia, temporal lobe epilepsy, Alzheimer’s disease, schizophrenia, and PTSD selectively perturb different parameters of the transition rule while leaving core syntax comparatively intact. Section 6 extends the framework cross-linguistically and developmentally, arguing that while surface encoding varies typologically, the binding mechanism remains invariant, and predicting that referential stabilization tracks event-segmentation precision rather than grammatical growth alone. Section 7 addresses comparative and alternative frameworks, systematically contrasting NULP with working-memory models, predictive-processing accounts, construction-based approaches, and pragmatic theories. Section 8 situates the proposal within broader questions about artificial intelligence and the biological foundations of meaning, clarifying what distinguishes neurally grounded reference from distributional simulation. Section 9 concludes the discussion.

## 2. Philosophical Reframing: From Grammar-Centrism to Cross-Modular Biology

### 2.1 Cartesian Roots and the Autonomy of Syntax

Biolinguistics inherits its intellectual foundations from Cartesian rationalism. Descartes famously argued that the creative and unbounded nature of language marks a qualitative distinction between humans and mechanical systems (Descartes, 1637/1984, as cited in Chomsky, 2006). Chomsky reformulated this insight in biological terms, treating language as a “mental organ” subject to naturalistic explanation (Chomsky, 1980; 2006; Pinker, 2009). This move inaugurated biolinguistic naturalism: language is a natural object, to be studied with the explanatory standards of the life sciences.

Methodologically, this tradition adopted what Chomsky (2005) termed Galilean idealization: isolating core principles underlying complex phenomena. In linguistics, this meant abstracting hierarchical structure and recursion from performance factors such as memory and communicative context (Chomsky, 1965, 2008; Collins, 2023). The result was an autonomous computational view of syntax, aligned with broader mechanistic decomposition in cognitive science (Bechtel & Richardson, 2010).

This modular orientation was reinforced by Fodor’s (1983) theory of mental modules and by generative architectures that decomposed grammar into specialized subsystems (e.g., Government & Binding; Haegeman, 2020). The biological grounding of language, on this view, lies in its computational specialization.

The philosophical consequence was clear: explanatory priority resided inside grammar. Meaning and reference were either downstream interpretive effects or structurally generated properties. This grammar-centrism shaped the trajectory of late 20th-century biolinguistics.

## 2.2 Modularity vs. Integration

Opposing traditions challenged this autonomy. Usage-based and cognitive-functional approaches argue that linguistic structure emerges from domain-general processes such as categorization, memory, embodiment, and social interaction (Lakoff, 1987; Langacker, 1987; Beckner et al., 2009; Bybee, 2010; Tomasello, 2010). Construction Grammar models linguistic knowledge as an inventory of form–meaning pairings learned through frequency, entrenchment, and analogy (Croft, 2001; Goldberg, 2006; Rosch, 1978; Taylor, 2003; Christiansen & Chater, 2016).

These traditions instantiate a deeper philosophical divide: reductionist modularism, in which language is explained via specialized computational subsystems, versus emergentist holism, in which language is explained through domain-general dynamic systems (Thelen & Smith, 1994; Clark, 2013). The central unresolved question is not whether language is biological, but where explanatory priority lies—within an autonomous syntactic faculty or in the interaction between grammar and broader cognitive systems. In this sense, however, the debate has remained largely conceptual.

Contemporary neuroscience complicates this dichotomy. Core syntactic computation reliably recruits a left-lateralized fronto-temporal network (Friederici, 2017; Friederici & Kotz, 2003), supporting specialization. Yet discourse coherence and referential continuity critically depend on hippocampal–prefrontal circuits (Race et al., 2015; Seixas-Lima, 2020; Smallwood et al., 2021).

The philosophical tension therefore reappears at the neural level: language is neither purely autonomous nor reducible to domain-general cognition. A biologically adequate theory must explain how specialized syntactic computations interact with memory systems to yield stable reference.

## 2.3 Limits of the Un-Cartesian Program

Hinzen and Sheehan’s (2013) Un-Cartesian Linguistics rejects the Cartesian view of language as a code for expressing independently given mental representations. Instead, it advances a constitutive thesis: grammatical structure generates conceptual content. Reference, on this view, is internal to syntax; grammar does not encode pre-existing thoughts but constitutes the objects and propositions available to cognition (Hinzen & Sheehan, 2013; Hinzen, 2014, see also Hinzen, 2017 for related discussion of how mental disorders are interpreted as grammatical problems). By eliminating the need for external grounding, the program dissolves the traditional gap between language and meaning

Philosophically, this is a decisive break from representational dualism. Neurocognitively, however, the architecture remains underspecified. Grammar is explanatorily primary, yet the mechanisms through which syntactic structure interacts with memory systems, event segmentation, or hippocampal indexing are left unclear. Contemporary neuroscience shows that discourse coherence and referential stabilization recruit hippocampal–medial prefrontal networks involved in relational binding and event updating (Eichenbaum, 2017; Baldassano et al., 2017; Zacks, 2020). If reference is fully internal to grammar, the constitutive role of these systems becomes theoretically ambiguous.

The tension sharpens in light of episodic memory research. The hippocampus supports conjunctive binding, relational encoding, and cross-temporal indexing (Davachi, 2006; Eichenbaum & Cohen, 2014; Griffiths & Fuentemilla, 2020)—precisely the operations required for maintaining identity across sentences and integrating events into discourse models. Yet within the Un-Cartesian framework, episodic indexing is not granted constitutive status; grammar retains explanatory primacy.

Clinical dissociations make this asymmetry difficult to ignore. Patients with hippocampal or medial temporal damage often preserve sentence-level syntax while showing marked impairments in discourse-level referential tracking (Kurczek et al., 2013; Race et al., 2015). Similar patterns occur in early Alzheimer’s disease and temporal lobe epilepsy, where grammatical well-formedness survives but cross-sentential coherence degrades (Duff et al., 2011; Taler & Phillips, 2008). If grammar alone constituted reference, such selective breakdown would be unexpected. Instead, the data suggest partial dissociation: syntactic structure building can remain intact while cross-temporal referential anchoring collapses.

Thus, while the Un-Cartesian Program successfully rejects classical dualism, it appears to retain a deeper grammar-centrism. By assigning constitutive primacy to grammar without specifying how episodic indexing and event segmentation participate in referential stabilization, it underestimates the biological complexity of reference as a cross-modular achievement.

## 2.4 Why Reference Forces Architectural Revision

Reference reveals a structural asymmetry at the heart of grammar-centrism. Syntactic computation successfully delivers hierarchical combinatorial structure: it builds phrases, encodes dependency, and determines the formal conditions under which expressions are interpreted. Yet the stabilization of reference—especially across sentences and over time—demands operations that exceed structural combination alone. To sustain reference, the system must anchor expressions to temporally situated events, track participants across evolving discourse, update event representations as new information arrives, and preserve cross-sentential continuity. These requirements implicate neural systems classically associated with episodic memory and event segmentation, particularly hippocampal–prefrontal networks (Buzsáki, 2006; Lisman & Jensen, 2013; Hasson et al., 2015). In this sense, reference exposes the limits of a purely grammar-internal explanation.

NULP accepts the Un-Cartesian rejection of language as a mere code but rejects the claim that grammar alone generates reference. Instead, it advances a cross-modular thesis: reference emerges when syntactic phase closure aligns with hippocampally indexed event updating under prefrontal control. Syntax provides structured availability conditions; memory supplies temporally grounded content; control systems regulate their coordination. Referential stabilization is thus a product of structured interaction rather than any single component.

This reframing preserves specialization while introducing mechanistic grounding. Syntax retains its internal computational principles, but memory systems are causally implicated in stabilizing discourse entities. Reference is not a primitive encoded in grammar, but a system-level property arising from constrained interaction.

Mechanistically, hippocampal–prefrontal networks support conjunctive indexing and discourse organization (Bechtel & Richardson, 2010). During comprehension, multiple candidate bindings may transiently coexist. Coherent reference emerges only when cross-modular coordination stabilizes one configuration and suppresses alternatives. Stability is achieved, not given.

When hippocampal–prefrontal coupling degrades—as in amnesia or schizophrenia—local syntactic computation may remain intact while referential tracking collapses. This dissociation makes the architectural point clear: reference cannot be derived from grammar alone.

Biolinguistics therefore needs to move beyond the opposition between grammatical autonomy and cognitive holism. Language instead emerges from the coordinated interaction of specialized structural computation and temporally grounded memory systems under dynamic control constraints. Section 3 specifies this coordination formally and empirically.

## 3. The Mechanistic Architecture of Reference

### 3.1 Phase-Based Syntax and Episodic Segmentation: Two Independent Rhythmic Systems

The term phase is employed here in two strictly non-identical senses that must be carefully distinguished. In generative grammar, a syntactic phase is a formal – computational construct defined by the operation of Transfer (Chomsky 2000, 2001, 2008; Boeckx 2014). It designates a point in the derivation at which a segment of hierarchical structure becomes locally complete and is rendered eligible for interpretation and externalization.

By contrast, a hippocampal phase refers to temporally delimited cycles of neural activity that organize episodic encoding and event segmentation (Lisman & Jensen 2013; Griffiths & Fuentemilla 2020; Zacks 2020). These neural phases regulate when event models are updated, reorganized, consolidated, or reinstated. Here, phase denotes a neurophysiological temporal window rather than a formal boundary in a derivation.

The two notions are therefore not ontologically equivalent. One belongs to a computational theory of representation; the other to the temporal dynamics of neural systems. The Phase Alignment Hypothesis does not collapse this distinction, nor does it claim that syntactic phases are literally implemented as neural oscillations. Instead, it proposes a coordination relation between availability conditions across levels of description. Syntactic phase closure determines when structured representations become eligible for transfer beyond the narrow syntactic workspace, while episodic segmentation determines when event models are permissive to updating. Alignment, in this framework, refers to the temporal coincidence of these eligibility windows. It is a relation of coordinated timing under distinct principles, not an identity of mechanisms.

### 3.1.1 Evidence for Hierarchical Segmentation in Language

Converging psycholinguistic and neurophysiological evidence indicates that language comprehension unfolds through hierarchically organized temporal segmentation, rather than as a continuous undifferentiated stream. Magnetoencephalography (MEG) studies demonstrate that prosodic boundaries enhance the neural representation of syntactic constituents, revealing an interaction between abstract linguistic structure and low-frequency oscillatory dynamics during online processing (Degano et al., 2024). Beyond prosodic modulation, cross-frequency neural coupling—particularly phase–amplitude interactions—has been shown to scale with the number of syntactic constituents in natural speech, suggesting that hierarchical structure constrains temporal prediction and oscillatory alignment in the cortex (Weissbart & Martin, 2024). Complementary MEG findings further indicate that low-frequency rhythmic activity tracks multi-word chunks even when prosodic cues are controlled, consistent with temporally organized structural segmentation at the syntactic level (Chalas et al., 2024). Context-dependent encoding of sentence structure in low-frequency cortical activity provides additional support for the view that neural dynamics instantiate layered parsing operations rather than simple linear integration (Chen, 2025).

Evidence from other methodologies converges on the same conclusion. Event-related potential (ERP) research identifies closure-positive shifts (CPS) at prosodic and syntactic boundaries, marking discrete moments of structural consolidation during comprehension. Eye-tracking studies similarly report increased fixation durations at clause transitions, reflecting integration and updating demands at hierarchical junctures (Rayner et al., 2000; Peter et al., 2014).

Taken together, these findings support a model in which comprehension proceeds through rhythmically organized, hierarchically structured segments. At the same time, the precise relationship between neurophysiological segmentation and formally defined generative phases remains theoretically controversial. The present proposal therefore adopts a conservative interpretation: the empirical record substantiates hierarchical temporal segmentation in language processing, but it does not assume a one-to-one isomorphism between neural boundary signals and syntactic phase definitions.

### 3.1.2 Episodic Segmentation and Boundary Dynamics

The episodic memory system exhibits its own structured temporal organization, providing an independent source of segmentation in cognition. Rather than encoding experience as an uninterrupted flow, the hippocampus partitions continuous input into discrete event units (Zacks 2020). Empirical work shows that event boundaries are accompanied by increases in hippocampal activity and by measurable reorganization of representational patterns, consistent with updating or restructuring of event models (Ben-Yakov & Henson 2018; Solomon et al. 2019). These findings indicate that episodic encoding proceeds through temporally delimited transitions rather than gradual accumulation alone.

One influential proposal suggests that theta–gamma coupling may constitute a neural mechanism underlying such segmentation (Lisman & Jensen 2013; Griffiths & Fuentemilla 2020). On this view, cross-frequency interactions structure the temporal packaging of information into bounded units. However, the generality of theta–gamma coupling as a universal mechanism remains debated, with evidence indicating that cross-frequency coupling effects can vary depending on task demands, recording modalities, and analytic methods.

For the purposes of NULP, the theoretical commitment is deliberately minimal. The account does not require theta–gamma coupling as a necessary or exclusive mechanism. What is required is simply that episodic updating occurs within temporally bounded windows and that cross-regional coordination transiently increases at event transitions. These conditions can, in principle, be realized by multiple neural implementations. The architectural claim therefore concerns the existence of structured boundary dynamics in episodic systems, not the exclusive endorsement of any single oscillatory mechanism.

### 3.1.3 The Core Insight

Both syntax and episodic memory exhibit internally structured, temporally organized dynamics, but they do so under distinct principles. Syntactic computation proceeds through derivational stages that define points of structural completion and interpretive availability, while episodic memory organizes experience into temporally bounded event units that regulate when updating and consolidation occur. Each system is therefore independently segmented and hierarchically constrained.

The Phase Alignment Hypothesis builds on this parallel by proposing a coordination condition between them. Referential anchoring becomes possible when windows of syntactic closure temporally coincide with windows of episodic updating. In such moments, structurally completed representations are available precisely when event models are permissive to modification or indexing. Reference, on this view, cannot be reduced to syntax alone, nor to memory alone. It arises from the conditional coordination of two independently structured systems whose temporal dynamics partially align.

## 3.2 The Phase Alignment Hypothesis as a Mechanistic Architecture

The Phase Alignment Hypothesis is not a metaphor about timing, synchrony, or co-activation. It is a mechanistic proposal specifying how two structured computational systems—syntax and episodic memory—interact under principled constraints. The hypothesis does not claim that the systems merely synchronize oscillations or operate in loose parallelism. Rather, it defines the precise conditions under which structured representations generated by phase-based syntactic computation become eligible for integration into a dynamically maintained episodic event model.

In this framework, alignment is defined as a conditional state transition over structured representations. A syntactic phase must first yield a transfer-eligible object: a hierarchically organized structure that is complete within the derivational workspace. At the same time, the currently active event model must register sufficient relational prediction error to trigger updating pressure, indicating that the discourse model cannot be stably maintained without modification. In addition, cross-regional coordination—such as hippocampal–prefrontal coherence—must remain above a minimal control threshold to permit stable integration rather than fragmentation. Only when these conditions jointly obtain does the system instantiate a new conjunctive index linking the syntactic output to the episodic model. Alignment, therefore, is not a descriptive label for temporal coincidence but a precisely defined operation governing when structured representations undergo state transition into stabilized referential commitments.

### 3.2.1 Formatting Syntactic Structure for Hippocampal Processing

A mechanistic account cannot begin with “alignment” itself. It must begin with a representational compatibility constraint: what exactly is being aligned, and in what format?

Language unfolds incrementally. Syntax builds hierarchical structure step by step and stabilizes computation at phase closure (e.g., *v*P, CP). Phase closure yields a locally complete object that is transfer-eligible: a structured representation containing hierarchical configuration, valued features, role assignments, and referential indices.

Episodic memory operates under a different computational regime. The hippocampus does not encode derivational trees or hierarchical geometry. Instead, it encodes relational bindings: conjunctive representations that bind entities to roles within temporally structured event models.

This asymmetry creates an interface problem. If syntactic output is not representationally consumable by hippocampal indexing mechanisms, then no binding operation can be defined. Syntactic trees cannot be transferred “as trees.” A formatting transformation is therefore required. At phase closure at time $t$, syntax yields a structured object:

$$S_t = \langle \text{Hierarchy, Role Assignments, Indices, Temporal Features} \rangle$$

This object is hierarchically organized and derivationally structured. However, hippocampal encoding operates over relational bindings. The Phase Alignment Hypothesis therefore posits a deterministic formatting function:

$$E_t = F(S_t)$$

where $E_t$ is a compressed event vector suitable for relational encoding. A canonical representation takes the form:

$$E_t = [\, e_i, \textit{AGENT}(x_1), \textit{THEME}(x_2), \textit{GOAL}(x_3), \textit{TENSE}(t_i), \textit{ASPECT}(a_i) \,].$$

This transformation is not truth-conditional interpretation. It is structural compression. Hierarchical dominance relations are mapped onto role-slot structure. Referential indices become token identities. Temporal features anchor the event in model time. What is preserved is relational organization, not syntactic geometry.

Formatting therefore constitutes the first computational level of the architecture. Only once hierarchical structure has been transformed into relational space can prediction error be computed over it, and only then can binding be defined.

### 3.2.2 Prediction Error and Boundary-Gated Control

At any moment $t$, the episodic system maintains an active event model, denoted $M_t$. This model is not a static memory trace but a dynamically maintained attractor state encoding expectations about participants, roles, and unfolding event structure. When a new compressed event vector $E_t$ arrives from syntactic phase output, the system does not immediately bind it. Instead, it evaluates compatibility.

Prediction error is formally defined as the divergence between the predicted relational structure generated from $M_t$ and the incoming relational vector $E_t$:

$$PE(t)=D(Predict\ (M_t), E_t)$$

Here, $D$ denotes a divergence metric. Depending on implementation, this may take the form of Euclidean distance in a structured embedding space, KL divergence between probability distributions over role slots, or a discrete mismatch count over role–participant assignments. The architecture requires only that the comparison be formally computable.

Prediction error here is relational rather than lexical. It measures divergence in role binding, participant identity, or temporal anchoring — not word-level anomaly. Structural changes that disrupt the coherence of the current event attractor increase $PE(t)$.

Event boundary detection follows from this divergence computation. A boundary must be distinguished from both syntactic phase closure and surface discourse markers. In the present framework, a boundary is a dynamical transition in the episodic system. The system registers a boundary only when two constraints are satisfied. First, a magnitude condition: prediction error must exceed a threshold $\theta_1$. Second, a persistence condition: the elevated error must be sustained across a short temporal interval $\Delta t$. Formally:

$$BoundaryMemory(t) = 1 \text{ if and only if}$$
$$PE(t) > \theta_1 \text{ and } \Delta \text{PE(t) persists across } \Delta \text{t.}$$

The persistence constraint prevents transient noise from triggering unnecessary reindexing. Only stable destabilization of the attractor state permits segmentation. At the neural level, this corresponds to destabilization of recurrent conjunctive representations (e.g., in CA3), where sustained mismatch weakens the stability of the current relational encoding.

Prediction error alone does not guarantee alignment. It opens a transition window. Alignment is gated by the conjunction of structural availability and boundary detection. Binding occurs only when syntactic structure is available (PhaseSyntax(t) = 1), when the episodic system has detected a boundary (BoundaryMemory(t) = 1), when prediction error exceeds threshold, and when cross-regional coherence remains above a minimal stability parameter $\sigma$. Formally:

$$PhaseSyntax(t) = 1 \wedge BoundaryMemory(t) = 1 \wedge \text{Coherence(t)} > \sigma$$

If these joint conditions are satisfied, a new conjunctive index is created:

$$Bind(S_t, E_t).$$

If not, $E_t$ is assimilated into the existing event model $M_t$ via incremental update without reindexing. Alignment is therefore an error-driven state transition operating over structured representations under boundary-controlled conditions. It is neither automatic nor continuous. It occurs only when syntactic phase closure coincides with sustained destabilization of the current episodic attractor under stable cross-regional control. Reference, on this account, is not the trigger of alignment. It is the downstream consequence of a boundary-gated indexing mechanism that is independently motivated by general principles of event segmentation and predictive updating.

### 3.2.3 Binding and the Integrated Control Architecture

If prediction error opens a transition window and syntactic structure is available, the system does not merely co-activate representations. It performs a specific computational operation: binding. A mechanistic account must therefore specify both what binding consists in computationally and how it can be implemented neurally within a unified control architecture.

Computationally, binding is defined as a state update that transforms a transient relational configuration into a stabilized discourse commitment. When a compressed event vector $E_t$ becomes eligible for indexing, the system assigns discourse indices to the participants occupying role slots. These indices do not merely label entities; they establish persistent identity anchors that allow later retrieval under partial cues. Binding therefore performs three operations simultaneously: it assigns discourse indices to role participants, encodes the resulting relational structure as a conjunctive representation, and stores this representation for later cue-driven reinstatement. Formally, binding can be expressed as an encoding operation:

$$K_t = Encode\ (E_t)$$

followed by storage in an associative index structure:

$$Index\ [k_t] = E_t$$

Here, $k_t$ is not a copy of the event vector but a sparse index that points to it. Binding thus creates a sparse associative trace. The relational structure (who occupies which role in which temporally anchored event) is preserved through conjunctive encoding rather than through retention of hierarchical syntax. The index enables later reactivation when partial relational cues become available.

Crucially, binding is not information transfer between modules. It is conjunctive indexing. The syntactic system does not ‘send’ a tree to memory. Instead, a reformatted relational vector is encoded into a hippocampal-style sparse representation that stabilizes a discourse-level commitment. What persists is not derivational geometry but relational structure.

At the neural level, each computational component corresponds to a distinct stage within the hippocampal – medial temporal circuit. Role-slot representations are delivered through entorhinal cortex input coding, which translates relational structure into a format suitable for hippocampal processing (Witter et al., 2017; Knierim et al., 2014). Conjunctive encoding is implemented in the CA3 recurrent network, where sparse distributed representations bind participants to roles within an event attractor (Treves & Rolls, 1994; Rolls, 2013). Pattern separation in the dentate gyrus ensures that similar relational configurations are encoded distinctly, preventing interference across discourse events (Leutgeb et al., 2007; Yassa & Stark, 2011). Index storage corresponds to the stabilization of a sparse CA3 attractor state, consistent with hippocampal indexing theory (Teyler & DiScenna, 1986; Teyler & Rudy, 2007). Retrieval under partial cues is achieved through CA3 pattern completion, reinstating the stored relational configuration from fragmentary input (Gold & Kesner, 2005). Stabilization of the indexed state is supported by hippocampal – prefrontal theta coherence, which coordinates encoding and maintenance processes across regions (Buzsáki, 2006; Lisman & Jensen, 2013; Siapas et al., 2005). Under this specification, binding is neither semantic interpretation nor pragmatic inference. It is conjunctive indexing within a recurrent attractor system that stabilizes relational commitments across time.

### 3.2.4 Computational Model: Integrated Control Architecture

The preceding subsections defined the representational format, the divergence computation, and the indexing operation. What remains is to specify how these components jointly unfold over time as a single control architecture. The system evolves in discrete time steps. At each time t, four state variables are active: An event attractor $M_t$, A relational input vector $E_t$ (when available), A prediction-error signal $\mathrm{PE}(t)$, A sparse associative index store $k$. No additional hidden controller is assumed; the architecture is fully determined by the interaction of these explicitly defined variables.

Processing proceeds as a conditional transition dynamic. First, syntactic computation proceeds incrementally. When a phase boundary is reached, $\mathrm{PhaseSyntax(t)} = 1$, and a compressed relational vector $E_t$ becomes available for cross-system evaluation. If no phase boundary is reached, the episodic system continues in attractor-maintenance mode. No state transition is considered. When $E_t$ becomes available, the system evaluates compatibility. The active attractor $M_t$ generates a predicted relational configuration. The divergence between prediction and input yields the prediction-error signal $PE(t)$, which quantifies the relational instability of the current attractor state.

The system then evaluates whether the destabilization is transient or structural. If $PE(t)$ remains below threshold or fails to persist across a short temporal window, the system remains in assimilation mode. In assimilation mode:

$$M_{t+1} = \text{Update}(M_t, E_t)$$

The existing event attractor is incrementally adjusted. No new index is created. Discourse continuity is preserved. In this regime, the system behaves as a stable recurrent network gradually updating its internal state.

If, however, prediction error exceeds threshold and satisfies the persistence condition, the system registers $\text{BoundaryMemory(t)} = 1$. At this point, a second conjunction is evaluated:

$$\text{PhaseSyntax(t)} = 1 \wedge \text{BoundaryMemory(t)} = 1 \wedge \text{Coherence(t)} > \sigma$$

If this joint condition holds, the system transitions into reinitialization mode. Reinitialization differs fundamentally from incremental updating. The relational vector $E_t$ is encoded into a sparse index $\mathrm{k_t}$, stored in associative memory, and the attractor state is reinitialized around this newly encoded structure $E_t$. Formally:

$$\mathrm{k_t} = \text{Encode}(\mathrm{E_t})$$

$$\text{Index}[\mathrm{k_t}] = \mathrm{E_t}$$

$$\mathrm{M_{t+1}} = \text{Initialize}(\mathrm{E_t})$$

This operation does not merely update the current model. It creates a new relational anchor in discourse memory. The system therefore alternates between two computational regimes: continuous attractor updating and error-triggered indexed reinitialization. Prediction error governs the switch between these regimes. Phase closure governs when structured input becomes eligible for switching.

Under this specification, phase alignment is implemented as a conditional state transition in a recurrent-indexed dynamical system. Below threshold, the system behaves as a stable attractor. Above threshold, the system resets and creates a new index. Reference emerges when indexed reinitialization successfully stabilizes relational commitments across time. If threshold conditions are never satisfied, the system over-assimilates and fails to segment discourse. If cross-regional coherence is disrupted, binding fails despite structurally available input.

Because all state variables and transition rules are explicitly defined, the architecture is fully simulatable. A minimal implementation would require a recurrent network to realize the attractor dynamics of $M_t$, a divergence function computing $PE(t)$, a thresholded gating mechanism, and a sparse associative memory approximating hippocampal indexing. From these components, measurable outputs naturally follow: trajectories of prediction-error magnitude, boundary frequency, index load, retrieval accuracy, and characteristic failure patterns under parameter perturbation.

Phase alignment, on this account, is neither mere synchrony nor metaphorical coordination. It is a threshold-governed control rule regulating when relational structure is assimilated into an existing model and when it is reindexed as a new discourse anchor. When this control transition succeeds, discourse reference stabilizes across time. When it fails, syntactic computation may proceed locally intact, yet referential continuity collapses.

## 4. Discriminable Empirical Predictions

If linguistic reference is implemented as a threshold-gated state transition linking syntactic phase closure to hippocampal conjunctive indexing, the theory must yield predictions that are temporally specific, quantitatively constrained, and clearly distinguishable from those of competing accounts. A model of this kind cannot rest on the general claim that “memory contributes to language.” It must instead identify when reference stabilizes, under what measurable conditions, and with what characteristic failure patterns.

The architecture developed in Section 3.2 specifies four interacting components: structured phase release from syntax, relational prediction-error computation within the active event model, threshold-based gating, and sparse conjunctive indexing. Referential stabilization is not treated as a gradual strengthening process but as the outcome of a conditional transition governed by these jointly operating mechanisms. The timing of stabilization is constrained by the availability of a transfer-eligible syntactic object; its magnitude is constrained by the size and persistence of relational divergence; and its success depends on sufficient cross-regional coordination to permit indexed binding.

The empirical predictions that follow are therefore not generic correlates of memory engagement. They derive specifically from this conjunctive transition rule. Competing frameworks that appeal solely to working memory capacity, general integration difficulty, or pragmatic inference do not predict the same conditional dependence on phase timing, divergence magnitude, and coherence thresholds, which will be discussed in Section 7. The distinctiveness of NULP lies precisely in these jointly necessary conditions and in the measurable signatures they entail.

### 4.1 Temporal Phase-Locked Dynamics

The central empirical claim of NULP is that referential success depends on the temporal coordination between syntactic phase closure and hippocampal event segmentation. Reference does not arise merely from grammatical well-formedness or semantic plausibility. Rather, it requires that structured syntactic output becomes available for cross-system interaction within the temporal window in which the hippocampal system updates or stabilizes an event model. Referential stabilization is therefore temporally gated.

This claim can be tested using a Sentence – Event Desynchronization Paradigm. Participants process short narratives in which the alignment between syntactic phase boundaries and conceptual event boundaries is experimentally manipulated. Conceptual event boundaries are held constant, while the timing of syntactic phase closure (for example, CP closure) is shifted relative to those boundaries. In synchronized conditions, syntactic closure coincides with the hippocampal event-updating window. In desynchronized conditions, closure systematically falls outside that window.

NULP predicts that referential degradation will occur selectively in the desynchronized condition—specifically when syntactic closure fails to fall within the hippocampal updating window. Crucially, this degradation should arise even when sentences remain fully grammatical and locally coherent. The impairment reflects a failure of temporal eligibility for binding: the structured representation is released, but the hippocampal system is not in an update-permissive state. As a result, stable conjunctive indexing does not occur, and cross-sentential reference fails.

The predicted effect is boundary-specific rather than global. Referential breakdown should occur precisely at points of misalignment between phase closure and event updating, while surrounding processing remains intact. Moreover, the effect is predicted to be categorical rather than gradually proportional to processing difficulty. Once desynchronization exceeds the temporal gating threshold, referential stabilization collapses rather than declines smoothly. This discontinuity follows directly from the threshold-gated architecture proposed by NULP.

Thus, NULP predicts a boundary-locked failure profile under controlled temporal desynchronization. Disrupting the alignment between syntactic phase release and hippocampal event updating should selectively destabilize reference — even when grammatical structure and local interpretation remain intact. The prediction is temporally precise, mechanistically grounded, and directly derivable from the core architecture of the theory.

## 4.2 Phase-Indexed Temporal Window and Threshold Dynamics

If referential stabilization is governed by a phase-indexed gating mechanism, then it must unfold within a temporally constrained window relative to syntactic phase closure. The release of a phase-eligible representation renders relational information available for evaluation, but indexing must occur within the oscillatory limits of hippocampal updating.

Because hippocampal conjunctive encoding is organized by theta-band cycles (4 – 8 Hz), the stabilization window should be bounded by approximately two theta cycles. Let $t_p$ denote phase closure. The architecture predicts that successful indexing must occur within:

$$t_p < t < t_p + 2T_\theta$$

where $T_\theta \approx 125$ ms.

Empirically, this entails a narrow temporal signature: hippocampal–prefrontal theta coherence should increase shortly after phase closure ($\approx$ 80–120 ms), peak within $\approx$ 150–220 ms, and decay toward baseline before $\approx$ 300 ms. A diffuse integration effect extending broadly into later windows (e.g., 400–600 ms) would be incompatible with a gating architecture, because the state transition would already have resolved. The prediction is therefore not a general increase in coherence, but a phase-locked and temporally bounded burst.

Equally important is the predicted nonlinearity of the coherence–performance relationship. Referential stability $R$ depends on whether hippocampal–prefrontal coherence $C$ exceeds a minimal threshold $\sigma$. Below this threshold, conjunctive indexing fails categorically; above it, binding becomes possible. Formally, this can be expressed as:

$$R(C) = 0 \qquad \text{if } C < \sigma$$

$$R(C) = S(C - \sigma) \quad \text{if } C \geqslant \sigma$$

where $S$ is a saturating sigmoidal function. Near the threshold, small increases in coherence produce sharp gains in referential stability; once coherence is sufficiently strong, additional increases yield diminishing returns. The predicted profile is therefore collapse-like below threshold, steeply rising near threshold, and plateauing at higher coherence levels.

Together, these predictions define a tightly constrained dynamic: temporally bounded, phase-locked, and threshold-dependent. Referential success is expected to hinge on whether phase closure and hippocampal updating align within a narrow oscillatory window and whether cross-regional coherence surpasses a critical stability level during that interval. This combination of temporal specificity and nonlinear transition is a direct consequence of the phase-indexed gating architecture proposed by NULP.

## 4.3 Boundary-Specific Relational Prediction Error

If referential reindexing is triggered only when structural release coincides with sustained relational instability, then referential breakdown should exhibit a boundary-specific profile rather than a uniformly graded pattern across discourse.

The core prediction is one of localization. Errors should cluster at structural–event boundaries — precisely where competing event models become unstable and reindexing is required — rather than distribute proportionally to lexical difficulty, sentence length, or general processing load. Within-event regions should show relatively stable referential tracking, even under moderate complexity. By contrast, transitional points where discourse shifts from one event configuration to another should show abrupt increases in instability.

The predicted dynamic is discontinuous rather than continuous. As discourse approaches a transition point, behavioral and neural indicators of relational instability should increase. Once the boundary-triggered transition either succeeds (through successful reindexing) or fails (through gating breakdown), instability should rapidly collapse. The resulting trajectory is rise – transition – resolution, not smooth modulation. Referential processing is therefore punctuated at event boundaries rather than diffusely modulated across the entire discourse stream.

Crucially, the empirical signature is clustering and abrupt transition. If referential errors are evenly distributed across discourse, or increase gradually in proportion to general unpredictability, the boundary-gated architecture would be weakened. By contrast, consistent concentration of instability at structural – event boundaries — together with collapse-like resolution dynamics — would support the claim that referential stabilization depends on boundary-sensitive state transitions rather than on continuous integration difficulty.

In short, NULP predicts segmentation-linked discontinuities: stability within events, punctuated instability at transitions, and rapid resolution once the boundary-triggered binding process either succeeds or fails.

## 4.3 Nonlinear Collapse Under Index Load

The conjunctive indexing mechanism proposed in NULP is explicitly sparse and attractor-based. Each stabilized event is encoded as a distinct index pointing to a structured relational configuration. This sparsity allows pattern separation across event states, but it also introduces a capacity constraint: as the number of concurrently active indices increases, overlap between attractor representations becomes more likely. Let $L$ denote active index load and $\kappa$ denote the system’s separation capacity. Referential stability $R$ is predicted to exhibit a tipping-point dynamic rather than a linear decline.

$$
\begin{aligned}
&R(L) \approx \text{Stable} && L < \kappa \\
&R(L) \approx \text{abrupt collapse} && L \geqslant \kappa
\end{aligned}
$$

When $L < \kappa$, pattern separation preserves distinct event indices and discourse tracking remains stable. Once $L \geqslant \kappa$, attractor overlap induces catastrophic interference, producing an abrupt collapse of referential stability.

This collapse is not predicted to manifest as gradual weakening or simple forgetting. Instead, the failure mode should be structured. Because interference occurs at the level of relational attractors, error patterns are expected to involve systematic misbinding: cross-event role swaps, intrusions from previously indexed states, or hybridized role assignments drawn from overlapping attractors. The breakdown therefore preserves structural form while corrupting identity mapping. Such error signatures differ qualitatively from omissions or general performance slowing.

The predicted profile is nonlinear and collapse-like. Stability is maintained up to a critical capacity, after which discourse coherence deteriorates abruptly due to attractor interference. This phase-transition dynamic follows directly from the sparse indexing architecture: separation either succeeds or fails, and once failure begins, interference spreads rapidly across overlapping representations. The result is not smooth decline but sudden destabilization under high index load.

## 4.5 Phase-Locked Interventional Prediction

If referential stabilization depends on a temporally gated eligibility window following syntactic phase closure, then causal enhancement of hippocampal – prefrontal coordination must exhibit strict timing specificity. The theory does not predict that increasing theta activity in a general or sustained manner will uniformly improve discourse processing. Rather, enhancement should be effective only when it coincides with the structurally defined transition window.

Specifically, theta-frequency stimulation designed to increase cross-regional coherence $C(t)$ should facilitate referential stabilization only when delivered within approximately 80 – 250 ms after phase closure $t_p$. Outside this window—whether substantially earlier or later—stimulation should fail to selectively enhance binding, because the state transition would either not yet be eligible or would already have resolved.

Equally crucial is structural dependence. Enhancement during lexical processing in the absence of phase closure should not improve pronoun resolution or cross-sentential reference tracking. Increased coherence alone is insufficient; structural availability remains a necessary precondition. The predicted effect is therefore not global memory facilitation, but phase-locked amplification of a boundary-triggered transition.

This sharply contrasts with generic memory-enhancement accounts, which would predict broad improvements across discourse tasks whenever hippocampal engagement is increased, independent of precise temporal alignment. Under such accounts, stimulation effects should generalize across lexical retrieval, semantic integration, and referential tracking.

NULP instead predicts boundary-specific, temporally constrained enhancement. If manipulation of theta coherence were shown to improve referential performance across broad temporal windows or independently of structural timing, the gating architecture would be undermined. The commitment to phase-locked causality therefore constitutes a direct and experimentally tractable falsification criterion.

## 4.5 What Would Falsify NULP?

A mechanistic theory must specify not only what it predicts, but also the empirical conditions under which it would fail. NULP is committed to a conjunctive transition rule linking syntactic phase closure, sustained relational prediction error, and threshold-gated hippocampal – prefrontal coherence. The framework would therefore be falsified if its temporally precise and nonlinear commitments were not borne out.

First, if referential success were found to occur without any phase-locked increase in hippocampal – prefrontal theta coherence within the predicted 80 – 300 ms window following syntactic phase closure, the temporal gating hypothesis would be undermined. The architecture does not merely predict some late integration effect; it requires a narrow, structurally anchored coherence burst tied to phase release. The absence of such timing specificity — or the presence of equally strong coherence increases at unrelated points—would contradict the model’s control assumptions.

Second, if the relationship between coherence magnitude and referential performance were consistently linear rather than threshold-based, the nonlinear gating dynamic would be disconfirmed. NULP predicts categorical failure below a minimal coherence threshold and sigmoidal saturation above it. A smooth proportional relationship across the full range would be more compatible with generic resource or integration accounts than with a state-transition mechanism.

Third, if referential degradation under increasing discourse complexity scaled gradually with index load rather than exhibiting a tipping-point collapse at separation capacity $\kappa$, the attractor-interference claim would be weakened. The theory predicts a nonlinear breakdown due to conjunctive indexing failure, not a continuous decline characteristic of generic working-memory limitation.

Fourth, if sustained relational prediction error alone were sufficient to trigger referential reinitialization in the absence of syntactic phase closure, the conjunctive dependency at the heart of the model would be invalidated. NULP requires structural availability as a necessary condition for transition; divergence without phase release should lead to modulation or assimilation, not full reset.

Finally, if neuromodulatory enhancement were shown to improve referential stability independently of temporal alignment—such that timing constraints could be bypassed without consequence — the proposed gating architecture would be compromised. The model predicts that coherence magnitude and timing jointly determine success; removing the timing constraint while preserving performance would undermine the temporal eligibility principle.

Any one of these outcomes would directly challenge the conjunctive transition rule that defines NULP. The theory therefore stands or falls not on broad claims about memory involvement in language, but on its specific commitments to phase-locked timing, nonlinear threshold dynamics, capacity-based tipping points, and structural–temporal conjunction.

## 5.Clinical Dissociation as Mechanistic Constraint

Clinical evidence does not merely illustrate NULP; it constrains it. A mechanistic theory earns explanatory legitimacy only insofar as it survives contact with selective disruption. If reference is implemented as a phase-indexed, threshold-gated conjunctive indexing mechanism linking syntactic phase closure to hippocampal event-model updating, then this architecture entails specific vulnerability profiles. It predicts that disrupting hippocampal–prefrontal coordination should selectively destabilize discourse-level reference while leaving core syntactic structure-building largely preserved.

This prediction is not a loose association between “memory” and “language.” It is a structural consequence of the asymmetric dependence specified in Section 3. Syntax generates hierarchical representations autonomously within its computational workspace. Referential stabilization, however, requires that phase-bounded syntactic outputs enter a hippocampally mediated indexing regime under boundary-sensitive gating. The two operations are dissociable in principle. If they are dissociable in principle, they should be dissociable in pathology.

Clinical populations therefore function as natural perturbation experiments on the architecture. Lesions, neurodegeneration, epileptiform disruption, and dysregulated oscillatory coordination selectively disturb components of the proposed control system. Each condition effectively perturbs one or more parameters of the transition rule—coherence threshold ($\sigma$), divergence threshold ($\theta_1$), separation capacity ($\kappa$), or segmentation precision ($\delta$ seg). The resulting behavioral profile provides a mechanistic readout of which component has failed.

The dissociation pattern is therefore not incidental—it is a mechanistic test case. If grammar collapses whenever reference collapses, the autonomy claim fails. If reference remains stable despite medial temporal disruption, the indexing claim fails. If impairments are uniformly graded rather than boundary-sensitive or threshold-like, the gating architecture is weakened. Clinical dissociation thus places non-negotiable constraints on the theory. It forces NULP to move beyond philosophical plausibility and into parameter-specific, falsifiable territory.

## 5.1 The Modularity Paradox Clarified

Clinical dissociation forces a conceptual clarification that is easy to obscure in purely theoretical discussion. The preservation of grammar alongside the collapse of discourse reference appears, at first glance, to threaten any integrated account of language. If reference depends on syntax, how can syntax survive when reference fails? The resolution lies in distinguishing computational autonomy from constitutive independence.

Syntactic computation is computationally autonomous. It can generate hierarchical structure, assign roles, value features, and complete phase-based derivations without requiring episodic memory to participate in the internal mechanics of structure building. The derivational workspace of syntax does not need hippocampal indexing in order to produce well-formed sentences. In this limited sense, grammar is autonomous.

However, autonomy at the level of computation does not entail independence at the level of function. The fact that syntax can build structure without memory does not imply that the products of syntax can achieve their communicative function—namely, stable reference — without memory. Grammar can construct hierarchical representations in isolation; it cannot, by itself, stabilize entities across time. Referential anchoring requires that phase-eligible syntactic outputs enter a conjunctive indexing regime that binds role–filler structure to temporally organized event models. This operation depends on hippocampal mechanisms of relational encoding and cross-temporal stabilization.

The distinction therefore dissolves the apparent paradox. Syntax is not dependent on the hippocampus for structure building. Reference is dependent on hippocampal indexing for cross-temporal stabilization. When reference collapses under medial temporal disruption while local grammar remains intact, this is not evidence against modular organization; it is evidence for a more precise modular architecture in which structure-building and event-indexing are distinct operations governed by different computational principles.

The dependence relation is asymmetric. Syntax does not require episodic indexing in order to compute hierarchical form. Referential stabilization, by contrast, requires both phase-eligible syntactic structure and hippocampal conjunctive indexing under boundary-sensitive gating. Structure building is independent in this narrow computational sense; reference stabilization is not. The architecture therefore predicts that damage to the indexing component should leave local grammaticality largely preserved while selectively degrading cross-sentential tracking and destabilizing event segmentation.

This asymmetric dependence is not a speculative inference. It is precisely the pattern documented in the clinical literature: intact morphosyntax coexisting with impaired narrative coherence, preserved sentence formation alongside referential drift, and structurally well-formed utterances that fail to anchor consistently across discourse. Rather than undermining a cross-modular account, these dissociations provide its strongest constraint.

## 5.2 Hippocampal Amnesia

Patients with bilateral hippocampal damage—most commonly following anoxia or herpes simplex encephalitis—provide a clear dissociation between syntactic structure-building and discourse-level reference. Despite profound episodic memory impairment, these patients often retain intact morphosyntax: they produce grammatically well-formed sentences with preserved agreement and embedding, and perform near normally on grammaticality judgments (Duff et al., 2011; Kurczek et al., 2013). What deteriorates is not sentence-level form, but cross-temporal referential stabilization—maintaining entities across clauses, integrating propositions into event models, and sustaining narrative coherence.

This asymmetry appears in both comprehension and production. In online comprehension, hippocampal amnesia selectively impairs pronoun resolution even when antecedents are locally available, indicating disruption in moment-by-moment referential integration rather than syntactic parsing *per se* (Kurczek et al., 2013). In discourse production, patients can generate stories, yet their narratives exhibit reduced cohesion, weaker cross-utterance integration, and referential drift (Race et al., 2015). Duff and colleagues describe this pattern as a breakdown in “language-and-memory-in-use,” where flexible maintenance of shared reference fails despite preserved generative capacity (Duff et al., 2011).

Importantly, the deficit is not reducible to a generic storage limitation. Under externally scaffolded conditions—such as pictorial support or collaborative context—narratives become more organized (Race et al., 2015). This suggests that narrative construction itself is not abolished; rather, the impairment lies in internally sustaining relational bindings when external support is removed. The critical contrast is therefore not “can vs. cannot narrate,” but whether discourse commitments can be stabilized through self-maintained cross-temporal indexing.

Converging neurophysiological evidence further implicates hippocampal computations in referential processing. Intracranial recording studies report hippocampal responses that track discourse referents and are reactivated during pronoun resolution, with weaker responses when interpretation fails (Piai et al., 2016). Such findings support the view that the hippocampus contributes to relational indexing in language, rather than serving as a passive mnemonic store.

Within NULP, this clinical profile receives a direct mechanistic interpretation. Phase-based syntactic computation remains intact, allowing grammatically well-formed clauses to be generated. What is selectively degraded is sparse conjunctive indexing—the operation that binds role–filler structure to temporally organized event models. The result is a characteristic behavioral pattern: local syntactic assembly proceeds normally, but durable discourse anchors fail to stabilize, producing weakened cross-sentential pronoun linking and temporal incoherence. This dissociation supports the view that the hippocampus functions as a computational substrate for cross-temporal referential binding rather than merely providing generic memory support.

## 5.3 Temporal Lobe Epilepsy

Temporal lobe epilepsy (TLE) provides a convergent test case for the architecture proposed by NULP. Unlike acute bilateral hippocampal amnesia, TLE involves chronic medial temporal dysfunction with variable lateralization and network disruption. If discourse-level reference depends on hippocampal conjunctive indexing and its coordination with distributed cortical systems, TLE should selectively destabilize referential coherence while leaving core morphosyntax relatively preserved.

Empirical findings broadly support this dissociation. Patients with TLE typically retain sentence-level grammar and can produce structurally well-formed clauses. However, their connected speech frequently shows reduced global coherence, topic maintenance difficulties, and referential ambiguity (Field et al., 2000; Stretton & Thompson, 2012). Reviews of language in TLE consistently report disproportionate impairment in discourse organization and pragmatic integration compared to basic grammatical competence (Helmstaedter & Witt, 2017). The breakdown becomes most visible in extended narrative tasks requiring sustained tracking of multiple participants and events across sentences.

Importantly, discourse instability in TLE does not scale linearly with syntactic complexity. Increasing embedding depth does not uniformly predict impairment. Rather, difficulties intensify when discourse requires maintaining multiple event representations and cross-sentential referential commitments. This pattern suggests disruption of relational maintenance rather than hierarchical structure-building.

Within NULP, TLE can be interpreted as a reduction in hippocampal pattern separation capacity—the mechanism that maintains distinct relational indices for different events (Yassa & Stark, 2011). When relational load increases, interference among event representations should rise nonlinearly, producing abrupt coherence breakdown once separation capacity is exceeded. Clinically, TLE discourse often shows this tipping-point dynamic: short utterances remain intact, whereas extended narratives display sudden referential drift or cross-event intrusions. Such a nonlinear vulnerability is more consistent with compromised conjunctive indexing than with a simple linear working-memory limitation.

TLE therefore reinforces the mechanistic dissociation central to NULP: partial medial temporal disruption is sufficient to destabilize discourse-level reference without dismantling the generative core of syntax. The vulnerability emerges under relational load, consistent with an attractor-based indexing architecture rather than a grammar-internal deficit.

## 5.4 Alzheimer’s Disease and Amnestic Mild Cognitive Impairment (aMCI)

Early Alzheimer’s disease (AD) and amnestic mild cognitive impairment (aMCI) offer a further test of NULP because neuropathology begins in medial temporal structures, including the hippocampus. In early stages, morphosyntax is often relatively preserved: patients produce grammatically well-formed sentences despite emerging discourse instability (Taler & Phillips, 2008). What deteriorates disproportionately is global coherence—stable referent tracking, thematic continuity, and cross-sentential integration (Ahmed et al., 2013; Forbes-McKay & Venneri, 2005).

Connected speech studies consistently report increased pronoun ambiguity, reduced narrative organization, and difficulty maintaining event structure across sentences in early AD (Ahmed et al., 2013; Drummond et al., 2015). These deficits are not well explained by grammar loss alone. Neurocognitive accounts instead emphasize early impairment in hippocampal pattern separation and event segmentation processes (Yassa & Stark, 2011). Event segmentation research further shows that medial temporal dysfunction disrupts the detection and encoding of event boundaries in continuous experience (Zacks et al., 2010; Kurby & Zacks, 2008).

Within NULP, this profile can be interpreted as degraded segmentation precision ($\delta$ seg). Syntactic phase computation may remain intact, but noisy event-boundary detection reduces reliable alignment between structural closure and episodic updating. The result is unstable referential anchoring: over-assimilation of new information into prior event models or premature shifts without clear boundary signals. Behaviorally, this appears as referential ambiguity and breakdown in cross-temporal tracking.

Critically, the architecture predicts a boundary-sensitive error distribution: referential failures should cluster around event transitions rather than scale uniformly with discourse length. This distinguishes segmentation-driven alignment failure from generalized working-memory decline or purely lexical deficits. Early AD and aMCI therefore provide a parameter-specific perturbation of the system—degrading event segmentation precision while leaving core syntactic computation relatively preserved—consistent with a phase-indexed, hippocampally mediated account of discourse reference.

## 5.5 Schizophrenia

Schizophrenia introduces a distinct perturbation of the proposed architecture. Unlike hippocampal amnesia or early Alzheimer’s disease, it does not abolish syntax or episodic memory outright. Many patients produce grammatically well-formed sentences with preserved agreement and embedding. Yet discourse frequently exhibits formal thought disorder—derailment, tangentiality, and referential instability across utterances (Andreasen, 1979; Covington et al., 2005). The breakdown is primarily relational and temporal rather than morphosyntactic.

Empirical studies support this dissociation. While sentence-level structure is often intact, coherence and cross-sentential integration are degraded (Kuperberg, 2010). Computational analyses reveal increased semantic drift and reduced global coherence despite preserved local grammaticality (Elvevåg et al., 2010). These findings indicate disruption in maintaining stable thematic and referential structure over time.

Neurophysiological evidence further constrains interpretation. Schizophrenia is associated with abnormal hippocampal – prefrontal connectivity and disrupted oscillatory coordination, particularly in the theta range (Lisman & Grace, 2005; Uhlhaas & Singer, 2010). Imaging studies show impaired medial temporal – frontal integration during relational and contextual processing (Meyer-Lindenberg et al., 2001; Anticevic et al., 2014). Such abnormalities suggest instability in large-scale coordination rather than loss of structural computation.

Within NULP, schizophrenia can thus be interpreted as a disturbance of gating dynamics linking syntactic output to hippocampal indexing. Structural derivations may reach closure, but unstable cross-system coherence undermines durable referential anchoring. The predicted outcome is not total collapse, but fluctuating instability—periods of over-assimilation, thematic drift, or abrupt referential shifts. This variability aligns with the clinical profile of thought disorder and supports the claim that stable reference depends on coordinated oscillatory dynamics rather than syntax alone.

## 5.6 Post-Traumatic Stress Disorder (PTSD)

PTSD introduces a distinct perturbation of the proposed architecture. Unlike hippocampal amnesia (reduced indexing capacity) or early Alzheimer’s disease (degraded segmentation precision), PTSD is characterized by dysregulated event-boundary processing and abnormal memory reactivation. Clinically, patients often produce grammatically well-formed discourse, yet narratives are fragmented, temporally unstable, and punctuated by intrusive recollections (Ehlers & Clark, 2000; Brewin, 2014).

Empirical work shows that trauma memories in PTSD are insufficiently integrated into broader autobiographical context and often encoded as perceptual fragments rather than coherently structured events (Brewin, 2014; Bisby et al., 2020). Neurobiologically, PTSD is associated with altered hippocampal structure and disrupted hippocampal – prefrontal connectivity, along with heightened amygdala-driven salience processing (Hayes et al., 2012; Logue et al., 2018; Liberzon & Abelson, 2016). These findings point to abnormalities in contextual modulation and boundary regulation rather than a simple storage deficit.

Within NULP, PTSD can therefore be interpreted as dysregulated gating of event segmentation. Heightened sensitivity to prediction error or salience signals may trigger excessive boundary detection, leading to over-segmentation and unstable reindexing. Alternatively, previously stored event indices may be hyper-reactivated, intruding into ongoing discourse and disrupting temporal coherence. In both cases, indexing capacity is not lost; rather, regulatory control over boundary-triggered updating is maladaptively tuned.

The predicted outcome is fragmentation rather than collapse: referential anchoring remains possible, but boundary control dynamics are unstable. PTSD thus reinforces the central claim of NULP that stable reference depends on precisely calibrated hippocampal–prefrontal gating mechanisms governing when relational commitments are formed and maintained across time.

## 5.7 Cross-Condition Convergence

When considered in isolation, each clinical condition reviewed above could be interpreted as evidence for a broadly stated interaction between language and memory. What gives them theoretical force is not their individual profiles, but their convergence under parameter-sensitive variation. Despite profound differences in etiology — acute hippocampal damage, epileptiform disruption, neurodegeneration, dysconnectivity in schizophrenia, and trauma-related dysregulation — a common structural pattern emerges: sentence-level syntax is largely preserved, while discourse-level referential stability is selectively compromised. What varies across disorders is not whether reference fails, but how it fails.

In bilateral hippocampal amnesia, the dominant signature is severe impairment of cross-sentential reference despite intact local grammar. Event boundaries may be detected, but stable conjunctive indices are not reliably formed or maintained. The resulting discourse profile reflects insufficient creation of durable relational anchors. In temporal lobe epilepsy, referential coherence often remains stable under low load but breaks down abruptly as discourse complexity increases, consistent with reduced pattern-separation capacity and tipping-point collapse once index load exceeds $\kappa$. In early Alzheimer’s disease and aMCI, grammar is initially preserved, yet referential stability degrades gradually in parallel with impaired event-boundary precision, consistent with decreased segmentation accuracy $\delta$ seg. Schizophrenia, by contrast, shows instability rather than collapse: syntactic structures are produced, but referential trajectories derail under conditions of disrupted hippocampal–prefrontal coherence, suggesting failure of the gating parameter $\sigma$. PTSD presents yet another profile: reference can be vivid and forceful, but segmentation is dysregulated, with hyper-boundary triggering or intrusive reactivation, consistent with maladaptive lowering of the divergence threshold $\theta_1$ or instability of attractor control.

Across these conditions, structure-building survives. Indexing dynamics fail. This convergence is not trivial. If syntax and reference were constitutively identical, they should degrade together. If reference were merely a function of general working-memory capacity, degradation should scale smoothly and uniformly across discourse contexts. If reference were purely pragmatic, lesion specificity in medial temporal structures would not produce systematic, parameter-sensitive patterns. Instead, what we observe is asymmetric dependence: syntax can operate without stable indexing, but stable discourse-level reference cannot operate without intact indexing dynamics.

The clinical landscape therefore functions as a multi-dimensional perturbation space for the proposed architecture. Each disorder selectively perturbs a distinct parameter of the binding rule—indexing capacity ($\kappa$), segmentation precision ($\delta$ seg), coherence threshold ($\sigma$), or divergence threshold ($\theta_1$)—and each produces a distinct behavioral signature. The failures are not homogeneous; they are structured. Some are nonlinear and collapse-like, others are instability-driven, others are fragmentation-prone. What unifies them is that the breakdown occurs at the level of cross-temporal relational stabilization rather than at the level of local syntactic computation.

From this convergence, several mechanistic constraints follow. First, syntax must be computationally autonomous in the narrow sense that its generative operations can proceed despite medial temporal disruption. Second, referential stabilization must depend on hippocampal or medial temporal mechanisms of conjunctive indexing. Third, failure profiles must exhibit nonlinear or boundary-sensitive characteristics, reflecting threshold-gated transitions rather than smooth capacity degradation. Fourth, distinct neuropathologies must yield distinct signatures depending on which parameter of the alignment rule is perturbed.

These constraints eliminate broad classes of alternative explanations. A grammar-only theory cannot explain why cross-sentential reference collapses while hierarchical structure remains intact. A generic working-memory theory cannot account for abrupt tipping points or boundary-clustered error distributions. A purely pragmatic account cannot predict the lesion specificity observed in medial temporal damage or the oscillatory coordination disturbances documented in schizophrenia.

Only a phase-indexed, threshold-gated conjunctive indexing architecture predicts the combined pattern: preservation of grammar, selective destabilization of discourse-level reference, and parameter-specific modes of breakdown under distinct neuropathologies. Clinical dissociation is therefore not supplementary illustration. It is a decisive mechanistic constraint on what a biologically adequate theory of reference must look like.

# 6. Cross-Linguistic and Developmental Generalization

## 6.1 Typological Variation and Mechanistic Invariance

A central commitment of NULP is that the mechanism responsible for referential stabilization is invariant across languages, even though its surface encoding varies dramatically. Cross-linguistic differences in argument realization, classifier systems, morphological richness, and discourse organization alter how referential information is distributed across morphology, syntax, and discourse, but they do not remove the computational requirement that entities be stabilized through binding within temporally structured event representations.

In canonical pro-drop systems such as Italian or Japanese, overt pronominal forms are frequently absent, and argument identification depends on agreement morphology, discourse continuity, or contextual inference (Rizzi, 2013; Huang, 1984). At the surface level, such systems might appear to reduce the need for explicit referential anchoring. However, psycholinguistic work demonstrates that null arguments remain tightly constrained by discourse accessibility and prominence hierarchies. For example, Carminati (2002) shows that null and overt pronouns in Italian are sensitive to structural position and discourse salience, while Kanno (2007) reports similar interpretive constraints in Japanese. The absence of phonological material does not eliminate the requirement that a participant role be integrated into a coherent event model. Under NULP, both null and overt arguments must enter a conjunctive index structure once a phase-delimited syntactic representation becomes available for cross-modular interaction. Surface omission shifts the evidential locus to morphology or discourse cues, but it does not abolish the binding operation itself.

Classifier languages such as Mandarin Chinese further illustrate this invariance. In Mandarin, nominal reference in quantified contexts requires classifier mediation, which has been argued to encode individuating and ontological structure at the syntax–semantics interface (Cheng & Sybesma, 1999; Her, 2012). Classifiers highlight distinctions such as shape, animacy, or boundedness, thereby refining entity typing. Yet classifier selection does not by itself secure discourse persistence. Referential tracking across clauses in Mandarin relies heavily on topic continuity and zero anaphora (Li, 1976). Empirical work on Chinese discourse processing confirms that coherence and referential interpretation are sensitive to discourse structure and event continuity rather than to classifier morphology alone (Yang et al., 1999). From the NULP perspective, classifiers constrain conceptual partitioning, but referential stabilization still depends on conjunctive indexing at event boundaries. Entity typing and entity persistence are distinct operations: the former shapes compatibility; the latter requires binding.

Languages with rich inflectional morphology, such as Turkish or Russian, overtly encode case, agreement, and aspectual distinctions, often reducing ambiguity in argument identification and temporal anchoring (Kornfilt, 2013; Timberlake, 2004). A grammar-centric account might predict that richer morphology diminishes reliance on memory-based stabilization mechanisms. NULP instead predicts that morphological cues modulate prediction error and facilitate alignment but do not replace the threshold-gated binding operation. Even when case marking uniquely identifies thematic roles, cross-sentential reference requires maintenance of conjunctively indexed participants across event updates. Morphological richness sharpens representational compatibility; it does not eliminate the need for indexing within temporally structured models.

Topic-prominent languages, again exemplified by Mandarin, organize discourse around information structure rather than purely syntactic subjecthood (Li, 1976). Topic continuity may extend across multiple clauses without overt pronouns, producing long-distance dependencies grounded in discourse prominence. While this structure might appear to privilege pragmatic coherence over structural computation, discourse studies indicate that topic shifts often align with event segmentation cues and increases in processing load (Chafe, 1994; Zacks et al., 2010). Event Segmentation Theory (Zacks et al., 2010) proposes that boundaries arise when predictions fail and event models are updated. If topic shifts coincide with such boundaries, referential instability should increase precisely at segmentation points.

NULP interprets this convergence as evidence that discourse prominence operates within the same mechanistic architecture: topics persist insofar as their indices remain embedded within active event representations. When segmentation shifts, the likelihood of referential re-evaluation rises.

The resulting generalization is explicit: surface encoding varies; the binding mechanism does not. Typological diversity modifies cue distribution, morphological marking, and discourse strategies, but the computational requirement of conjunctive indexing at phase-eligible boundaries remains invariant. If empirical investigation were to show that some languages stabilize reference without sensitivity to event boundaries or without any detectable cross-modular coordination, the invariance claim would be weakened. In the absence of such findings, cross-linguistic variation is compatible with mechanistic constancy.

## 6.2 Developmental Phase Alignment

A robust finding in acquisition is that children can display adult-like hierarchical structure building while still showing systematic difficulty in discourse-dependent reference, especially in pronoun interpretation and related binding phenomena (Crain & Thornton, 1998; Conroy et al., 2009). This developmental lag, by itself, does not uniquely support NULP: influential alternatives explain it via domain-general capacity limits, pragmatic immaturity, or still-developing executive control (Gathercole et al., 2004; Wellman et al., 2001). What is distinctive in the present account is a mechanistically constrained dependency between referential stabilization and the precision of nonlinguistic event segmentation.

Work on event segmentation suggests that sensitivity to structure in continuous action emerges early: even infants can use transitional/statistical structure and perceptual–kinematic cues to parse ongoing activity into units (Baldwin et al., 2008; Stahl et al., 2014). At the same time, the precision and adult-likeness of boundary placement—together with the stability of event-model updating—shows a protracted developmental trajectory, with continuing refinement through childhood and substantial individual differences (Zacks & Swallow, 2007; Levine et al., 2019; Duncan & Finn, 2025). Let $\delta_{seg}$ denote a child’s precision in detecting nonlinguistic event boundaries. NULP predicts that referential stabilization performance ($R_{child}$) covaries with $\delta_{seg}$ independently of syntactic proficiency, because the alignment mechanism constrains when discourse commitments can be consolidated relative to event-model transitions:

$$R_{child} \propto f(\delta seg), \text{ independent of SyntaxProficiency.}$$

Accordingly, a child may show intact hierarchical competence—e.g., embedding and agreement—yet still segment events coarsely or inconsistently. Under these conditions, NULP predicts boundary-clustered referential errors: failures of pronoun resolution, participant tracking, and discourse updating should concentrate at event transitions rather than distributing uniformly across discourse.

$$P(\text{Error} \mid \text{Boundary}) \gg P(\text{Error} \mid \text{Within-event}).$$

This predicted boundary sensitivity distinguishes NULP from competing maturation accounts. A general working-memory maturation hypothesis anticipates broadly distributed improvement as capacity expands, without a specific reason for errors to peak at event boundaries (Gathercole et al., 2004). A pragmatic maturation hypothesis ties improvement to discourse-general gains in mental-state reasoning and communicative inference, again without predicting systematic clustering specifically at boundary points (Wellman et al., 2001). By contrast, because NULP treats referential stabilization as gated by cross-modular timing, boundary transitions are exactly where instability should be maximal when segmentation precision is low.

Neurodevelopmental evidence makes this dependency plausible. Hippocampal–prefrontal interactions that support flexible integration and context-sensitive control exhibit a protracted maturation across childhood and adolescence (Calabro et al., 2019; Luna et al., 2010). More generally, large-scale oscillatory synchrony—crucial for temporally precise coordination among distributed systems—continues to develop through adolescence (Uhlhaas & Singer, 2010; Uhlhaas et al., 2009). In addition, functional maturation of executive systems during adolescence is well documented, consistent with the idea that coordination constraints (rather than syntactic competence *per se*) may be rate-limiting for stable discourse-level commitments (Satterthwaite et al., 2013). If referential stabilization depends on a temporally gated window following phase completion and on event-model updating at boundaries, then immature synchronization should yield disproportionate instability at precisely those transition points where event models must be revised. Developmental increases in coordination stability should therefore track selective reductions in boundary-sensitive referential errors—a pattern that is not entailed by syntax-only or capacity-only theories.

## 6.3 Predicted Dissociation Invariance

The cross-linguistic and developmental claims together generate a strong falsifiable commitment. NULP predicts that the dissociation between intact sentence-level grammar and degraded cross-sentential referential tracking—observed in hippocampal dysfunction—should generalize across typologically diverse languages. The surface manifestations may differ depending on pro-drop status, classifier systems, or morphological richness, but the structural dissociation should remain.

Formulated as a falsifiable statement: If the grammar–reference dissociation pattern varies fundamentally across languages—such that in some languages hippocampal disruption leaves cross-sentential reference intact while selectively impairing sentence-level syntax—then the core invariance claim of NULP is weakened.

Conversely, if across languages the impairment profile consistently targets event-boundary-sensitive referential stabilization while sparing core syntactic computation, the mechanistic invariance hypothesis gains support. The theory thus stands or falls not on isolated case studies, but on cross-linguistic convergence.

# 7. Comparative Analysis

This section positions the NULP against four influential families of accounts—(i) memory-based working memory models, (ii) predictive-processing approaches to comprehension and integration, (iii) construction grammar / usage-based models, and (iv) pragmatic theories of reference—and isolates what is uniquely explained by NULP. The key point is not that these frameworks are “wrong”; rather, they typically remain underspecified about (a) representational compatibility, (b) a mechanistic state-transition rule, and (c) temporally precise commitments linking syntactic phase closure to referential stabilization. NULP differs by making a discriminable claim: reference is stabilized by a threshold-gated state transition that couples phase-bounded syntactic output to hippocampal conjunctive indexing under prediction-error control (cf. Bind(St,Et) rule).

## 7.1 Memory-based approaches

Working-memory (WM) frameworks explain many language effects by appealing to limited-capacity buffering, domain-specific stores, and executive control. In the canonical Baddeley architecture, the episodic buffer was explicitly introduced as a limited-capacity mechanism for multimodal binding and integration with long-term memory (Baddeley, 2000; Baddeley, 2012). Capacity-based approaches further emphasize constraints on the number of concurrently maintained representations (Cowan, 2001). This makes WM accounts natural competitors for any theory that links memory to discourse reference.

Where WM accounts succeed is clear. They predict graded performance costs when dependency length increases (Gibson, 2000), when interference grows among structurally similar items (Lewis et al., 2006; Van Dyke & Johns, 2012), or when multiple candidate referents must be maintained in parallel. Such effects plausibly impact anaphora resolution and discourse coherence. Within this framework, referential difficulty is understood as a function of storage load and retrieval competition, yielding relatively continuous performance degradation as complexity increases.

However, WM accounts remain under-committed relative to NULP at several critical points. First, they do not posit a phase-locked transition rule. Capacity-based models predict load-sensitive degradation, but they do not entail a temporally delimited moment at which referential binding must either succeed or fail. By contrast, NULP predicts that the critical operation is not continuous buffering but a discrete transition triggered at syntactic phase closure and coordinated with temporally structured neural dynamics (Lisman & Jensen, 2013; Hasson et al., 2015).

Second, WM models are not committed to a specific event-structural binding format. The episodic buffer is described as a general integrative workspace (Baddeley, 2000), but it does not specify conjunctive role–filler indexing as the representational code underlying discourse reference. Contemporary memory research indicates that hippocampal systems implement relational and conjunctive binding mechanisms that support event-structured representations (Eichenbaum, 2017; Yonelinas et al., 2019).

NULP’s conjunctive index is therefore not merely “more memory,” but a specific representational solution for mapping phase-derived syntactic structure onto event-based priors.

Third, the predicted failure signature differs. Under pure WM limitation, errors should scale relatively smoothly with increasing load or interference (Lewis et al., 2006; Van Dyke & Johns, 2012). In contrast, neural evidence suggests that memory integration operates within temporally coordinated windows structured by theta dynamics (Lisman & Jensen, 2013; Buzsáki & Moser, 2013). NULP therefore predicts threshold-like breakdowns when prediction-error gating and cross-system coordination fail — even when local syntactic well-formedness is preserved. The contrast is not between “memory involved” and “memory absent,” but between continuous capacity degradation and phase-indexed state transitions.

NULP’s added explanatory value is thus a mechanistic dissociation. It transforms the generic claim that “memory helps reference” into a structured architectural proposal: syntax can remain computationally intact while discourse reference collapses because the phase-to-index transition fails, rather than because working-memory storage is globally saturated. This distinction cannot be derived from capacity limitations alone and requires a model in which discrete structural release interacts with conjunctive event indexing.

## 7.2 Predictive-processing accounts

Predictive-processing theories treat comprehension as hierarchical probabilistic inference that minimizes prediction error; this view is influential in cognitive science broadly (Clark, 2013) and in language specifically (Huettig, 2015; Kuperberg & Jaeger, 2016). Within this family, prediction can operate at multiple representational levels and may (or may not) involve strong commitments (“pre-activation” vs “commitment” debates) (Kuperberg & Jaeger, 2016). Neural formulations often emphasize hierarchical message passing and prediction-error minimization as a general computational motif (Friston, 2009, 2010).

Predictive-processing frameworks provide a compelling account of graded expectation effects, surprisal-like neural correlates, and probabilistic anticipatory processing across multiple linguistic levels (Huettig, 2015; Kuperberg & Jaeger, 2016). However, predictive-processing frameworks remain under-committed with respect to the timing and criteria of referential binding. Predictive accounts can describe updating and error minimization, but they often do not specify a discrete binding event that yields stable reference. NULP adds a claim about timing: binding eligibility is phase-indexed, not continuous. A gating threshold with a cross-system coordination term. Standard predictive-coding narratives do not require a threshold or a cross-structure coherence constraint to decide when a candidate referent becomes stabilized. NULP explicitly commits to a threshold-gated transition under prediction error and cross-system coordination ($PE(t) > \theta$ and $C(t) > \sigma$ style constraints), which makes the theory falsifiable in ways that generic predictive processing is not (Friston, 2010; Kuperberg & Jaeger, 2016).

NULP further distinguishes itself by offering a neurocomputational localization of referential stabilization. Predictive processing is typically formulated at a cortical hierarchy level; NULP adds a specific division of labor: syntactic phases generate structured candidate bindings; hippocampal conjunctive indexing supports event-structured referential stabilization, conditional on gating. NULP’s added explanatory value: It upgrades “prediction error minimization” into a binding criterion: prediction error is not merely reduced; it is used to gate phase-to-index transitions that determine whether reference becomes stable.

## 7.3 Construction grammar & usage-based models

Construction grammar and usage-based approaches argue that grammatical knowledge emerges from learned form–meaning pairings (“constructions”) and distributional generalizations over usage (Goldberg, 2006; Bybee, 2010). These theories provide powerful explanations of gradient acceptability, item-based learning trajectories, and the role of frequency and discourse in shaping linguistic behavior.

They explain why referring expressions track accessibility, frequency, and discourse patterns, and why learners acquire reference-related conventions through exposure and interaction (Bybee, 2010; Goldberg, 2006). Where they remain under-committed (relative to NULP) is the mechanism of cross-modular binding. Constructions link forms to meanings, but they do not specify a neurocomputational interface that maps phase-bounded syntactic structures onto event-model representations, nor do they predict a phase-locked neural signature of referential stabilization (Goldberg, 2006).

Usage-based models typically predict graded probabilistic behavior with experience and frequency; NULP predicts state transitions (bind vs. no-bind) driven by gating and coordination, yielding abrupt breakdowns and double dissociations under selective hippocampal disruption. Event-structural priors as a distinct computational substrate. Usage-based theories can acknowledge “memory” broadly, but they do not require conjunctive event indexing as the binding code.

The explanatory value that NULP adds is that it does not compete with distributional learning; it explains what distribution alone cannot — namely, how structured syntactic output becomes event-indexed reference under a falsifiable transition rule.

## 7.4 Pragmatic Theories of Reference

Pragmatic theories of reference explain referential choice and interpretation in terms of cooperative inference, discourse principles, and graded cognitive status. Grice’s (1975) cooperative framework formalizes how speakers select expressions under rational conversational reasoning. Building on this foundation, accessibility-based models propose that referring expressions encode different levels of cognitive status or discourse accessibility. Ariel (1990) argues that the form of a referring expression systematically correlates with the accessibility of its antecedent, while Gundel, Hedberg, and Zacharski (1993) formalize this mapping in the Givenness Hierarchy, proposing ordered cognitive statuses (e.g., in focus, activated, familiar) associated with specific morphosyntactic forms. These approaches capture robust empirical generalizations: pronouns preferentially target highly accessible antecedents; fuller descriptions signal lower accessibility; and discourse structure constrains referent tracking.

Further developments in pragmatic and discourse-centered accounts reinforce this descriptive success. Centering Theory (Grosz, Joshi, & Weinstein, 1995) models local coherence through ranked discourse entities, predicting pronoun interpretation patterns based on attentional state. Similarly, Kehler’s (2002) coherence-based account links referential interpretation to discourse relations. Together, these frameworks demonstrate that referential behavior is tightly structured by discourse accessibility and inferential reasoning.

Where pragmatic theories succeed, then, is in characterizing systematic mappings between form and discourse status and in framing interpretation as rational inference over contextual alternatives (Grice, 1975; Ariel, 1990; Gundel et al., 1993; Grosz et al., 1995). Where they remain comparatively under-committed—relative to NULP—is at the level of mechanistic implementation. Constructs such as “accessibility,” “activation,” or “givenness” are descriptively powerful, yet they are typically defined functionally rather than computationally. Pragmatic theories seldom specify how accessibility is dynamically computed in time, how it is updated at event transitions, or how it interfaces with phase-bounded syntactic outputs generated by hierarchical computation.

Crucially, pragmatic accessibility theories do not intrinsically predict that referential stabilization should be temporally locked to specific syntactic phase boundaries. Under these accounts, accessibility is a gradient discourse property shaped by attentional and inferential factors, but no formal link is established between syntactic closure points and the consolidation of discourse commitments. By contrast, NULP proposes that discourse accessibility must be implemented through a phase-indexed state transition: when a syntactic phase completes and becomes eligible for cross-modular interaction, referential content can be stabilized only if it successfully enters an event-indexed binding structure. This predicts that certain referential failures may cluster at phase boundaries — even when pragmatic cues remain available — because stabilization depends on threshold-gated coordination rather than inference alone.

A second point of divergence concerns neural commitments. Pragmatic theories are largely agnostic about neural timing and coordination constraints. While they are compatible with cognitive architectures, they do not entail specific oscillatory windows, gating thresholds, or cross-system synchronization requirements. NULP, in contrast, predicts that referential stabilization depends on temporally precise coordination between syntactic output and memory-based indexing mechanisms. This aligns with evidence that discourse updating and referential integration recruit medial temporal and prefrontal systems associated with memory binding and contextual integration (Kurczek et al., 2013; Duff & Brown-Schmidt, 2012). Such findings suggest that discourse-level reference engages systems beyond pragmatic inference *per se*, supporting the need for an implemented substrate.

The explanatory gain of NULP is therefore not the rejection of pragmatic generalizations, but their grounding. Accessibility and givenness are reinterpreted as emergent computational consequences of whether phase outputs successfully enter event-indexed hippocampal bindings under gating constraints. Pragmatic principles describe the surface regularities of form – status mapping; NULP proposes a mechanistic architecture that explains how those statuses are stabilized, maintained, or disrupted in real time.

## 7.5 Summary: NULP’s discriminable commitments

Across these comparisons, NULP is distinguished by three commitments that alternative frameworks typically do not jointly provide: Phase-indexed eligibility: referential binding is triggered at identifiable syntactic phase boundaries rather than continuously. Threshold-gated state transition: binding success is governed by a quantitative gating rule (prediction error + cross-system coordination), yielding non-linear failure signatures not predicted by smooth capacity or purely probabilistic accounts. Conjunctive event indexing as the binding code: the hippocampal solution is sparse relational indexing of role – filler structure, enabling stable reference even when surface cues are ambiguous. These commitments are precisely what allow NULP to generate temporally specific, quantitatively constrained predictions (as developed in Section 3.2) that discriminate it from “working memory helps reference,” generic predictive coding, usage-based learning, or purely pragmatic accessibility accounts (Baddeley, 2000; Clark, 2013; Friston, 2010; Goldberg, 2006; Gundel et al., 1993; Kuperberg & Jaeger, 2016).

# 8. Reference as the Core of Biolinguistics

## 8.1 Reference in Theoretical and Biolinguistic Traditions

Reference has long been central to philosophy of language and linguistics. Classical accounts (Frege, 1960; Davidson, 1967) established reference as the bridge between language and reality, though without specifying its cognitive implementation. Contemporary psycholinguistic and neurolinguistic work instead investigates how reference is computed online, implicating predictive processing and distributed neural systems beyond classical language areas (Ryskin & Nieuwland, 2023; Hagoort, 2020).

Within the Chomskyan tradition, syntax was treated as an autonomous generative system, with reference relegated to the conceptual–intentional interface (Chomsky, 2000, 2008). In contrast, pragmatic and cognitive-functional approaches emphasized contextual enrichment and general cognition in fixing reference (Recanati, 2010; Lakoff, 1987; Tomasello, 2010). Recent neurocognitive models suggest dynamic interaction between language-specific and domain-general systems during reference resolution (Hagoort & Indefrey, 2014; Fedorenko et al., 2024).

NULP reframes reference as the core explanandum of language. Unlike Un-Cartesian accounts that locate reference within grammar (Hinzen & Sheehan, 2013), NULP proposes that syntax supplies hierarchical form while episodic memory provides temporally structured content; their phase-aligned integration via hippocampal indexing yields referential stabilization (Shi, 2024). Reference is thus neither reducible to grammar nor to context alone, but emerges from cross-modular coordination grounded in neurocognitive architecture.

## 8.2 Reframing the “Named Problems”

The clinical evidence reviewed above illustrates, from one concrete empirical angle, how NULP reorients our understanding of linguistic phenomena through a cross-modular lens. This perspective motivates a reframing of biolinguistics around reference as the central explanandum. The aim of NULP is not to replace established solutions to the classical “named problems” of biolinguistics, but to re-specify what those problems are ultimately about. Rather than asking how grammar alone is possible, NULP asks how grammatically generated structures become referentially anchored, productively deployed, and evolutionarily functional in real cognitive systems. This shift narrows the explanatory role of episodic memory—memory does not generate syntax—but at the same time sharpens its necessity: without temporally structured event representations, syntactic computations cannot be stabilized into referential acts that support discourse, communication, and creative thought.

### 8.2.1 Plato’s Problem: Acquisition without Rich Input

Plato’s Problem concerns how children acquire a highly structured grammatical system from impoverished linguistic input. Crucially, NULP does not claim that episodic memory is necessary for the acquisition of core syntactic competence. Indeed, evidence that children with severe episodic memory impairments can still acquire grammar supports the modular separability of syntax and memory (Vargha-Khadem et al., 1997; Baddeley et al., 2001).

NULP instead proposes a division of explanatory labor. Core syntactic knowledge, hierarchical structure, locality, and compositionality, can be acquired via domain-specific learning biases and minimal exposure, consistent with generative accounts. Episodic memory does not solve poverty of stimulus; rather, it constrains how acquired grammatical forms are mapped onto stable referential domains.

The prediction is therefore selective: children with impaired episodic memory should acquire grammatical rules but show systematic difficulties in discourse-level reference, temporal anchoring, and narrative coherence. This prediction aligns with existing developmental and clinical observations and distinguishes NULP from accounts that treat reference as either fully grammatical or fully pragmatic. In this sense, NULP preserves the core insight of Plato’s Problem while relocating episodic memory from the acquisition of grammar to the acquisition of referential use.

### 8.2.2 Humboldt’s Problem: Infinite Use of Finite Means

Humboldt’s Problem concerns how a finite system yields unbounded expressive capacity. NULP explicitly rejects the idea that episodic memory explains linguistic infinity. Recursive combinatorial syntax remains both necessary and sufficient to generate an unbounded space of structural possibilities.

What episodic memory contributes is not generativity, but usability. Infinite syntactic generation alone does not explain why linguistic output is contextually appropriate, temporally coherent, or referentially stable across discourse. On the NULP view, syntax generates combinatorial possibilities without inherent anchoring, while episodic memory supplies structured event models that constrain, guide, and stabilize those possibilities as communicatively viable utterances.

This division of labor predicts a dissociation that grammar-only accounts do not anticipate: speakers with intact syntactic competence but impaired episodic memory should retain formal productivity while exhibiting discourse that is referentially diffuse, temporally unstable, or pragmatically incoherent. Evidence from hippocampal amnesia and schizophrenia conforms to this pattern.

NULP therefore does not compete with syntactic explanations of infinity. Instead, it explains why infinite generativity becomes usable language rather than arbitrary formal output.

### 8.2.3 Descarte’ s Problem: Creativity, Reference, and Event-Based Meaning

Descarte’s Problem—how language can be used creatively yet appropriately—cannot be resolved by grammatical computation alone. NULP re-specifies the explanatory target of this problem: not how syntax generates novelty, but how grammatically generated structures become referentially anchored and situationally meaningful in real communicative contexts.

On this account, creativity arises from the flexible alignment of syntactic templates with remembered, simulated, or anticipated events. Grammar provides the formal resources for recombination, but episodic memory supplies the temporally and causally structured representations that allow utterances to connect with entities, events, and situations. Novelty is thus not mere formal variation, but variation constrained by event-based models that track how the world is, was, or could be.

Episodic memory therefore plays a sharply delimited yet indispensable role. It does not generate grammatical structure, but it is required to transform structural novelty into referentially and pragmatically appropriate acts of communication. Descarte’s Problem, on this view, is not simply about unbounded productivity, but about how productivity becomes situated and meaningful—a capacity that emerges only when syntactic computation is aligned with the brain’s systems for constructing and navigating event-based representations.

### 8.2.4 Broca’s Problem: From Structural Localization to Referential Control

Broca’s Problem concerns the neural basis of language: how linguistic competence is implemented in the brain, and why damage to specific regions yields selective linguistic impairments. Classical formulations of this problem have often been interpreted in localizationist terms, asking whether syntax, morphology, or articulation can be mapped onto discrete cortical areas such as Broca’s region. NULP reframes this question by shifting the explanatory focus from where syntax is located to how syntactic structure participates in cross-modular control of reference.

On the NULP view, Broca’s area is not best understood as a repository of syntactic representations, nor as a grammar module in isolation. Instead, it functions as part of a broader prefrontal control network that regulates the timing, sequencing, and closure of syntactic phases, thereby determining when syntactic outputs become available for binding with memory-based representations. Broca’s Problem is thus re-specified as a question about interface control: how phase-based syntactic computation is coordinated with other cognitive systems, especially episodic memory.

This reframing helps explain long-standing dissociations in aphasia. Patients with damage to Broca’s area often show relatively preserved lexical knowledge and conceptual understanding, yet struggle with hierarchical structuring, dependency resolution, and discourse coherence. Under NULP, these deficits are not solely grammatical. Rather, impaired phase control disrupts the temporal alignment between syntactic closure and hippocampal event segmentation, leading to failures of referential anchoring even when local meaning remains accessible.

Crucially, this perspective predicts complementary dissociations. Hippocampal damage yields the inverse profile: syntax remains largely intact, but discourse reference collapses due to failures in event indexing and maintenance. Broca’s aphasia and hippocampal amnesia therefore instantiate two sides of the same architecture: one disrupts the structural control of binding opportunities, the other disrupts the contentful indexing required for reference. Neither deficit alone explains reference; only their coordinated operation does.

In this sense, NULP does not deny the importance of Broca’s area for language. It clarifies it. Broca’s Problem is no longer about locating grammar in cortex, but about understanding how prefrontal systems enable syntactic phases to function as control points in a temporally extended, memory-integrated system of reference. This reframing aligns Broca’s Problem with the broader aim of NULP: explaining not how syntax exists in the brain, but how syntax becomes usable, referential, and communicatively effective in real time.

### 8.2.5 Darwin’s Problem: Evolutionary Origins of Language

Standard evolutionary accounts of language typically focus on the emergence of syntactic recursion, externalization, or social communication pressures. Claims that language involved the “co-option” of memory systems risk vacuity unless they yield distinct evolutionary predictions. NULP offers three such predictions. First, if reference depends on phase alignment between syntax and episodic memory, then evolutionary changes should be observable not merely in syntactic capacity, but in connectivity between hippocampal and prefrontal regions supporting temporal integration. This predicts that hominin evolution involved enhanced hippocampal–prefrontal coordination beyond what is observed in non-human primates, independent of raw memory capacity.

Second, NULP predicts that the evolutionary emergence of language coincides with increased temporal depth in cognition — the ability to construct, maintain, and linguistically manipulate extended event models—rather than with recursion alone. This distinguishes NULP from accounts that equate language evolution solely with hierarchical structure-building.

Third, the framework predicts comparative dissociations: species or systems capable of complex sequence learning or memory without syntactic phase structure should fail to exhibit human-like reference, while systems with hierarchical combinatorics but limited episodic integration should exhibit structurally complex but semantically unstable communication.

These predictions differentiate NULP from generic co-option narratives by specifying which memory functions matter, how they interact with syntax, and where evolutionary pressure should be detectable.

### 8.2.6 Turing’s Problem

This reframing bears directly on what may be called Turing’s Problem: whether behavioral indistinguishability from human language users entails equivalence at the level of underlying mechanisms. In its classical formulation, the Turing Test evaluates intelligence behaviorally (Turing, 2007). Contemporary LLMs have made this issue newly concrete: transformer-based systems trained on massive corpora can generate syntactically well-formed, distributionally coherent, and pragmatically sensitive text at scale (Brown et al., 2020; OpenAI, 2023). From the perspective of NULP, this development is not a refutation but an empirical clarification. The theory does not deny that artificial systems can approximate linguistic competence at increasingly sophisticated functional levels. Its claim is narrower and mechanistically specific: the processes that stabilize human reference depend on cross-temporal binding operations that are not yet fully realized in current AI architectures.

Importantly, this is not a claim of logical impossibility. NULP does not assume that hippocampal circuitry is the only conceivable substrate for reference, nor that biological tissue is in principle required. Rather, it advances a conditional thesis about humans: in our species, referential stabilization emerges when hierarchically structured syntactic output is aligned with temporally indexed event models through recurrent, dynamically updated memory processes. Neurocognitive research implicates hippocampal – prefrontal interactions in relational binding, discourse integration, and cross-sentential reference (Duff & Brown-Schmidt, 2012; Kurczek et al., 2013; Eichenbaum, 2017). These systems support the construction and maintenance of situation models that track who did what to whom across time. Whether artificial systems could implement functionally equivalent mechanisms in silicon—via recurrent memory, structured world models, or alternative substrates—remains an open empirical question. What can be stated with confidence is that standard transformer architectures, as originally formulated (Vaswani et al., 2017), optimize next-token prediction over contextual embeddings without intrinsically maintaining dynamically updated, event-indexed episodic models.

The contrast between human language and current LLMs is therefore architectural rather than merely performance-based. Human reference depends on coordinated interaction between medial temporal and frontal systems embedded in perceptual and sensorimotor experience, enabling temporally extended event modeling (Zacks et al., 2010; Hasson et al., 2015). Linguistic forms are anchored in lived events and embodied contexts. By contrast, transformers compute attention-weighted representations over token sequences, learning statistical regularities via gradient-based optimization (Vaswani et al., 2017; Brown et al., 2020). Their internal states encode high-dimensional contextual embeddings, but they do not intrinsically represent events as durably indexed, cross-temporal structures grounded in interaction with the world.

This architectural distinction illuminates widely discussed limitations of LLMs, including hallucinations and breakdowns in long-range coherence. Empirical studies show that models frequently generate plausible but factually unsupported content, reflecting overreliance on distributional priors rather than stable world models (Ji et al., 2023). Similarly, performance on long-context benchmarks reveals degradation when relevant evidence is sparsely distributed, when reasoning requires multi-hop integration, or when outputs must remain globally consistent across extended sequences (Liu et al., 2023). Effective context utilization often falls substantially below nominal context-window size, indicating compression and reweighting rather than durable indexing. These patterns are consistent with architectures that approximate contextual coherence through statistical aggregation rather than through conjunctively bound event models.

Recent architectural extensions partially address these limitations. Retrieval-augmented generation integrates external memory stores to supplement parametric knowledge (Lewis et al., 2020; Gao et al., 2023). Memory-augmented transformers and long-context strategies expand effective context windows and improve entity tracking under structured prompting (Borgeaud et al., 2022; Press et al., 2021). These developments demonstrate that aspects of referential structure can be simulated through enriched context representations and retrieval mechanisms. However, such systems typically rely on externally queried, static memory rather than on internally constructed, continuously updated episodic models with threshold-gated binding and event-boundary sensitivity.

For NULP, the upshot is therefore not that “LLMs cannot refer,” but that the mechanistic basis of stable reference remains an open design problem. The relevant question becomes architectural: which ingredients — persistent internal state maintenance, event-model updating, durable conjunctive indexing, temporally gated binding, and control policies governing update timing — are necessary for robust referential stabilization? Which of these are only partially approximated in current transformer-based or retrieval-augmented systems? By treating artificial systems as empirical control cases rather than metaphysical foils, the theory sharpens its commitments. Turing’s Problem thus shifts from a binary test of behavioral equivalence to a research program: specifying the architectural conditions under which linguistic simulation might transition into genuinely stable, temporally anchored referential competence.

## 8.3 Reframing the “Bio” in Biolinguistics

What, exactly, is the “bio” in biolinguistics? Historically, the term has oscillated between two poles: language as an innate computational system centered on syntax, and language as embedded in broader evolutionary, neural, and cognitive architectures. NULP sharpens this contrast by relocating the biological core of language from grammar alone to the stabilization of reference. On this view, what is biologically distinctive is not recursion in isolation, but the capacity to bind hierarchically structured linguistic forms to temporally organized experience.

Under this reframing, the “bio” in biolinguistics should not be equated with biological material *per se*, nor reduced to a domain-specific syntactic module. It designates a class of mechanisms through which linguistic structure becomes anchored to temporally structured experience. These mechanisms enable referential stability across discourse: speakers and listeners track entities, events, and perspectives over time by constructing and updating event-structured situation models and maintaining durable indices for “who did what, when, and where.” The biological core of language is therefore cross-modular: a phase-aligned coordination of syntax, memory, and executive control systems that stabilizes reference through controlled updating and indexing.

This definition also clarifies what the “bio” claim does not entail. It does not assert that biological tissue is necessary in principle. Rather, it makes a mechanistic commitment about humans: human-like reference depends on cross-temporal binding operations—event segmentation, durable conjunctive indexing, and control policies governing when incoming information triggers assimilation versus reindexing. Whether artificial systems can implement functionally equivalent mechanisms is an open empirical question.

Contemporary AI systems provide a crucial contrast case. LLMs achieve impressive fluency through large-scale statistical optimization over text corpora. Yet they do so without hippocampal indexing, endogenous event segmentation, or intrinsically structured temporal scaffolding. As emphasized by Bender and Koller (2020) and Mahowald et al. (2024), such systems can generate structurally coherent outputs while remaining semantically ungrounded in the sense of lacking internally maintained situation models. Hallucinations, on this view, are not merely surface-level errors but reflect reliance on probabilistically likely continuations when contextual constraints are weak, rather than constraints imposed by a dynamically updated event representation.

At the same time, recent AI research complicates any simplistic contrast between “biological memory” and “machine memory.” Memory in contemporary LLMs is no longer a monolithic parameter store but a layered architecture. Current systems combine (i) extended in-context working memory via long context windows and attention variants, (ii) externalized non-parametric memory through retrieval-augmented generation (RAG), and (iii) increasingly explicit agentic memory-management policies that determine what to store, compress, retrieve, and reuse (Gao et al., 2023; Mialon et al., 2023). Retrieval-augmented frameworks integrate dense or sparse external memory directly into generation pipelines (Lewis et al., 2020; Gao et al., 2023), while survey work emphasizes the emergence of multi-tier memory hierarchies combining parametric and non-parametric components (Mialon et al., 2023).

At the architectural level, transformer variants have sought to overcome the quadratic cost of attention and the practical limits of short context. Compressive Transformer introduced memory compression across segments (Rae et al., 2020). Subsequent developments such as Transformer-XL-style recurrence (Dai et al., 2019), blockwise or sliding-window attention (Beltagy et al., 2020), and more recent linear-attention or state-space-inspired hybrids (Gu & Dao, 2024) demonstrate that transformer-based systems are not intrinsically confined to narrow context windows. Empirical analyses of long-context utilization, however, reveal that nominal window size and effective evidence integration can diverge sharply (Liu et al., 2023). Thus, while architectural innovations expand the representational horizon, the functional exploitation of that horizon remains uneven.

Benchmark-driven analyses increasingly highlight the distinction between advertised and effective context length in large language models. Controlled evaluations show that performance degrades when tasks require aggregation of sparsely distributed evidence, multi-hop reasoning across distant segments, or sustained resistance to distractor interference. For example, Lost in the Middle demonstrates systematic underutilization of mid-sequence information and strong positional biases even in models trained for extended context (Liu et al., 2023; Hsieh et al., 2024). Similar findings are reported in LongBench, where long-context reasoning becomes brittle under distributed dependency load and high information density (Bai et al., 2024). Experimental manipulations of information distance further reveal that the separation between relevant pieces of evidence itself induces reasoning bias (Tian et al., 2024).

These limitations do not entail architectural impossibility; they may reflect properties of training distributions, objective-function biases, or attention-allocation dynamics rather than fundamental representational incapacity (Gao et al., 2023; Lu et al., 2024). Nevertheless, the empirical pattern indicates that robust, internally reorganized event models—capable of maintaining durable indices across extended discourse—are not yet reliably implemented. Apparent long-range coherence often depends on retrieval heuristics, summarization, or surface-level token continuation rather than internally regulated event restructuring.

What remains distinctive in NULP, therefore, is not a substrate claim about “biology,” but a specific control hypothesis about referential stabilization. Reference is characterized as a threshold-gated state transition linking (i) structurally defined phase release, (ii) relational prediction-error computation, and (iii) sparse conjunctive indexing that reorganizes an event model when divergence exceeds threshold. The central empirical question is not whether LLMs can maintain local coherence or even long-range entity tracking under favorable conditions, but whether they implement an internal control loop that decides when to reindex event structure under relational prediction error.

This reframing converts a philosophical contrast into a discriminable empirical program. If an artificial architecture were to implement a functionally equivalent event-indexing loop—learning when to reorganize an internal event state and maintaining durable indices that support cue-based reinstatement—it should display NULP-like signatures: nonlinear threshold effects, boundary-linked transitions, and structured misbinding under overload. If, instead, improvements arise primarily from retrieval, summarization, or heuristic preprocessing without an internally regulated update mechanism, behavioral success may coexist with mechanistic divergence.

Recent work on long-narrative mention resolution and entity tracking suggests that standard benchmarks can overestimate referential competence and that more ecologically valid evaluations expose fragilities in distributed reference maintenance (Bai et al., 2024).

Seen in this light, AI does not undermine the “bio” in biolinguistics; it sharpens it. Artificial systems demonstrate how much of linguistic form—syntactic well-formedness, distributional patterning, and local coherence—can be simulated through large-scale statistical optimization (Brown et al., 2020; OpenAI, 2023). At the same time, their current limitations help delineate what remains distinctive about human language: temporally anchored event modeling, cross-modular binding, and controlled reindexing across discourse. Biolinguistics 3.0 thus need not define itself in opposition to artificial intelligence, but in dialogue with it. Its task is to specify the organizational principles that render human language a biological phenomenon, while remaining open to the possibility that future artificial systems may instantiate functional analogues through different architectural realizations.

## 9. Conclusion

The NULP reconceptualizes biolinguistics by treating reference as a product of cross-domain interaction, through which linguistic structures are anchored to temporally organized experience. This shift moves us beyond grammar-centrism: syntax alone, while computationally precise, cannot fully explain the coherence and creativity of language use. Nor does episodic memory alone suffice without the scaffolding of hierarchical structure. It is through their temporal and computational alignment, instantiated in hippocampal phase coding and syntactic phases, that human language acquires its distinctive power to bind words to worlds. NULP does not merely add another theory to biolinguistics; it offers a philosophical reorientation. By moving beyond reductionism toward complexity, and by locating reference at the center of linguistic explanation, it redefines the scope of the field. Human language, on this view, is not simply a computational code but a neurocognitive symphony, where syntax and memory intertwine to produce the uniquely biological phenomenon of reference.

## Funding declaration

The author declares that no funds, grants, or other financial support were received during the preparation of this manuscript.

## Data availability

Data sharing is not applicable to this research as no data were generated or analysed.

## Author contribution

The author, ER S, confirms sole responsibility for the conception and design of the study, the development of the theoretical framework, the analysis and interpretation of relevant literature, and the drafting, writing, and critical revision of the manuscript.

## Ethical approval

This study does not involve human participants or their data so no informed consent and other forms of ethical approve is needed.

## Informed consent

This article does not contain any studies with human participants performed by any of the authors.